%% file: main.tex
\pdfoutput=1
\documentclass[11pt]{article}
\usepackage[margin=1in]{geometry}
\usepackage{amsmath,amssymb,amsthm}
\usepackage{graphicx}
\usepackage[round]{natbib}
\newtheorem{theorem}{Theorem}
\newtheorem{proposition}{Proposition}
\newtheorem{corollary}{Corollary}
\newtheorem{lemma}{Lemma}
\theoremstyle{definition}
\newtheorem{definition}{Definition}
\newtheorem{assumption}{Assumption}
\newtheorem{remark}{Remark}
\newenvironment{keywords}{\par\medskip\noindent\textit{Keywords:} }{\par}
\newcommand{\figurefile}[2]{\centering\includegraphics[width=#1]{#2.pdf}}

\input{macros}
\input{statements}

\input{generated/num_numbers}
\input{generated/num_decision}

\input{generated/num_decision_only}

\input{generated/num_coverage}

\input{generated/num_stopping}

\input{generated/num_threshold}

\input{generated/num_mixture}

\input{generated/num_average}

\input{generated/num_sensitivity}

\input{generated/num_example}

\input{generated/num_strict}

\input{generated/num_coverage_short}

\input{generated/num_significant}

\input{generated/num_fixed}

\input{generated/num_binary}

\input{generated/num_joint}
\input{generated/num_variance}

\input{generated/num_unbounded}
\input{generated/num_width}
\input{generated/num_heavy}
\input{generated/num_geometry}

\input{generated/num_flip}
\begin{document}

\title{The price of anytime-valid coverage given an interim selection}

\author{Xin Luo\thanks{Pfizer AS, Drammensveien 288, 0283 Oslo, Norway.}
\and Maria Kudela\thanks{Pfizer Inc., 610 Main Street, Cambridge, Massachusetts 02139, U.S.A.}
\and Margaret Gamalo\thanks{Pfizer Inc., 500 Arcola Road, Collegeville, Pennsylvania 19426, U.S.A.}}
\date{}

\maketitle

\begin{abstract}
Adaptive enrichment trials select subgroups at interim analyses and monitor them. Under strict selection, procedures controlling the false coverage rate can miss a selected effect with probability above the level. For independent subgroups, one-parameter models and prespecified rules, we determine the price of covering a selected effect given the decision at all later times. The interim evidence equals the evidence in the decision, which is lost, plus what remains given each decision, on average. Given selection, conditioning keeps what remains and splitting discards it. No test of power one valid given the decision and the other subgroups' interim data stops earlier in expectation than a bound set by it. Against a fixed alternative, conditioning uses the smallest threshold with this validity, up to the excess over the boundary, and the e-value Benjamini--Yekutieli test is faster only with a smaller one. For normal outcomes with known variance, a normal mixture of conditional likelihood ratios attains the bound up to a bounded and a doubly logarithmic term, which no test of power one avoids on average over alternatives as the level decreases. With one selection look its confidence sets are intervals, asymptotically balls of the unadjusted radius in the conditional Fisher metric.
\end{abstract}


\section{Introduction}
\label{sec:introduction}

In an adaptive enrichment trial, data from $K$ prespecified subgroups are reviewed at an interim analysis, or at several, and a prespecified rule decides which of the subgroups continue to be enrolled. A recent example is the ENRICH trial of early surgical removal of intracerebral hemorrhage, see \citet{pradilla2024trial}. In this trial an adaptation rule was triggered after 175 of the 300 patients had been enrolled, and all later patients had lobar hemorrhages. After such a decision, the selected subgroups are monitored, often at several further looks, until a conclusion is reached.

Two features of this setting invalidate the usual confidence interval for the effect in a selected subgroup. First, selection favors subgroups whose interim estimates are high. The estimate is thereby biased upward and the interval is shifted with it. Second, monitoring at data-dependent times breaks the coverage of an interval that was designed for a single analysis. Guidance on adaptive designs asks for reliable estimates of treatment effects after an adaptation and points out that the usual intervals may not have the correct coverage \citep{fda2019adaptive,ich2025e20}. When only one of the two problems is present, well-developed remedies exist. For two-stage designs, \citet{li2026confidence} give intervals with exact coverage conditional on the interim decision and \citet{li2026unbiased} give conditionally unbiased estimators, as do \citet{stallard2018uniformly} for multi-arm multi-stage trials with any specified selection rule, whereas \citet{zhu2026confidence} consider designs with two subgroups that can also stop at the interim analysis and give asymptotically valid conditional intervals and estimators. For a parameter that is not selected, confidence sequences cover at all times simultaneously \citep{robbins1970statistical,howard2021time}, and e-values and e-processes provide a general calculus for such guarantees \citep{grunwald2024safe,ramdas2025hypothesis}. In this article, we consider the situation where both problems are present, and we ask what a guarantee for the subgroup that was selected costs.

Two simple procedures handle both problems, and they give different guarantees. Widening keeps all the data and applies to the selected subgroups the e-value version, due to \citet{xu2024post}, of the adjustment of \citet{benjamini2005false}. More precisely, when $R$ of the $K$ subgroups are selected, the threshold of each selected e-process is raised by the factor $K/R$, and the false coverage rate, i.e.\ the expected proportion of reported intervals that miss, is then controlled for any selection rule. Splitting discards the interim data and builds a confidence sequence from the later observations, which covers the effect of a selected subgroup at all later times with probability at least $1 - \alpha$ given the interim decision. The second guarantee implies the first (Corollary~\ref{cor:fcr}), but not conversely, since the false coverage rate is an average over all trials, in which a trial without a reported interval counts as zero, and over the intervals reported in a trial, and it thereby does not protect the subgroup that was selected. When a subgroup without effect is selected since its interim $z$-statistic exceeds $2.326$, the widened sequence with the factor $K/R = 5$ of a trial in which one of five subgroups is selected, which controls the false coverage rate at $5\%$, excludes the true value at some look within $600$ observations with probability $\numCovFiveStrict\%$ given selection, and the unadjusted sequence does so with probability $\numCovUnadjStrict\%$ (Section~\ref{sec:numerical}). The error probability over all trials, which confirmatory adaptive designs control, is an average of the same kind. In our running example, a two-stage design with a combination test \citep{lehmacher1999adaptive} at the one-sided level $0.025$ declares a continuing subgroup without effect with probability $\numFixNullGivenOneEighty\%$ (Section~\ref{sec:numerical-stopping}). How much the guarantees differ depends on how strict the rule is. In two two-stage designs of realistic size, one with a mild rule and one in which the best of four subgroups continues, the unadjusted and the widened sequence did not miss more often than the nominal level given a decision. In a third, in which a subpopulation continues only if its interim result is significant at the one-sided level $\numSigLevel\%$, one subpopulation continued alone in $\numSigNullOneProb\%$ of the trials when neither had an effect. When it was then monitored after every observation, the two sequences missed its effect at some look with probability $\numSigNullOneEverUnadj\%$ and $\numSigNullOneEverWiden\%$, against $\numSigNullOneFinalUnadj\%$ and $\numSigNullOneFinalWiden\%$ at the final analysis alone, although their false coverage rates were at most $\numSigFcrMaxUnadj\%$.

Conditioning is a second procedure with the stronger guarantee, and it keeps part of the interim data. Since the selection rule is prespecified, the subgroups are independent and the outcomes follow a model with one parameter, the probability that a subgroup is selected, given the other subgroups' interim data, is a known function of its effect, and the likelihood ratio of the data conditional on selection is a nonnegative martingale after the interim analysis. By mixing this likelihood ratio over alternatives we get an e-process, which we call the selective e-process, and by inverting it a confidence sequence that covers the effect of a selected subgroup given the interim decision, at all later times. Throughout, conditional validity means validity given the decision and the other subgroups' interim data, and when subgroups are dropped at several looks the decision comprises the sets that continue after each of them. The validity of this construction is immediate, and we state it as a proposition. Our subject is the price of the guarantee, i.e.\ how much of the interim evidence a procedure with coverage given the decision can use, how soon it can reach a conclusion, and what it loses relative to procedures with the weaker guarantees.

The first result is an exact account of the interim evidence, where evidence is the expected logarithm of a likelihood ratio under the alternative. We state it for independent observations from a family with one real parameter, in which one observation carries the evidence $\KLone$, the Kullback--Leibler divergence between the two hypotheses. The normal model with known variance, in which $\KLone = \delta^2/2$ for an alternative at distance $\delta$ from the null value, is the leading case. With one selection look, the evidence $\none\KLone$ in the interim observations of a subgroup is the sum of the evidence in the decision itself, which a procedure that conditions on the decision cannot use, and of the evidence that remains given each decision, averaged over the decisions, and with several looks the same holds for the observations that the subgroup yields up to the last selection look (Section~\ref{sec:gain}). This account is the counterpart, for the Kullback--Leibler divergence, of the decomposition of the Fisher information of \citet{fithian2014optimal}. Given selection, the remainder is an amount $G$, which conditioning keeps and splitting discards. It is a Kullback--Leibler divergence between conditional laws of the interim data, in the normal model it is positive and, under the rules in common use, at most $\none\delta^2/2$, and the conditional likelihood ratio maximizes the expected logarithm among all conditionally valid e-variables (Theorem~\ref{thm:gain}). The second result is a lower bound. No conditionally valid sequential test of power one can stop earlier in expectation than a bound determined by $G$, and the selective test against the true alternative attains this bound up to the excess over the boundary, whose expectation stays bounded as $\alpha \to 0$ in the normal model (Theorems~\ref{thm:compare}(iii) and~\ref{thm:lower}). The selective confidence sequence does not know the alternative. For normal outcomes and at every level, the evidence that a test with power one against every alternative collects beyond the bound is, on average over the alternatives, at least a quantity that accounts for $\numAvgShareFive\%$ of the average excess of the selective sequence at $\alpha = 0.05$ in our running example and that grows like $\log\log(1/\alpha)/2$ as $\alpha \to 0$, and the selective sequence attains the bound up to this term and a bounded term (Theorem~\ref{thm:mixture}).

The third result is the price relative to widening, which has the weaker guarantee. Against a fixed alternative, conditioning and widening are the same sequential test (Proposition~\ref{prop:representation}), in which conditioning multiplies the threshold by the likelihood ratio of the selection event and widening multiplies it by $K/R$, so that the price is a difference of two thresholds and either procedure can stop earlier (Theorem~\ref{thm:compare}). The threshold of conditioning is the smallest constant for which the likelihood ratio remains a conditionally valid e-process, and a single test of level $\alpha$ can lower it by at most an expected excess over the boundary (Corollary~\ref{cor:threshold}). Under a threshold rule the first factor is fixed by the design and the second is observed at the interim analysis, under a rule that continues a fixed number of subgroups it is the reverse, and under a rule with a margin both are observed there. The same comparison holds when both procedures are made to control the familywise error rate (Remark~\ref{rem:fwer}). Conditioning is thus not the faster procedure in general, and we report what it loses. In fourteen simulated designs it needed fewer observations than splitting throughout, but it was faster than widening by more than two standard errors in $\numCondFaster$ designs and slower in $\numCondSlower$. In the two-stage designs with a mild rule and with a rule that requires a significant interim result its sets were wider than those of widening, and in the running example the design with a combination test and one final analysis declared a subgroup with the effect with probability $80\%$ after $\numFixTotalOneEighty$ observations in total, whereas the selective sequence reached this probability only after $\numFixEightyPointOneCond$ observations and needed $\numFixMeanOneCond$ on average (Section~\ref{sec:numerical}). These losses are the measured price of coverage given the decision and of validity at every time. The most powerful test with one final analysis whose level holds given the decision needed $\numFixCondTotalOneEighty$ observations for the same power, so that $\numFixPriceDecisionOneEighty$ of the $\numFixPriceBothOneEighty$ observations between the combination test and the selective sequence are the price of validity given the decision.

For normal outcomes we also describe the confidence set. When the mixing law is normal and selection takes place at one look, the set is an interval at every time, and under rules that select large interim means its upper limit never exceeds that of the unadjusted sequence when the mixing law is symmetric (Proposition~\ref{prop:shape}). With one look and such a rule, its lower limit at the moment of selection is infinite or finite according to the moment generating function of the mixing law, and it is finite afterwards (Proposition~\ref{prop:bounded}). These results have a geometric interpretation, which starts from exponential families. Given selection, the data of an exponential family form an exponential family again, whose potential is that of the model plus the logarithm of the selection probability (Lemma~\ref{lem:condmodel}). For normal outcomes and the rules in common use this logarithm is concave, and the cost of conditioning is the gap between this function and its tangent. Moreover, selection then shrinks the Fisher metric, and in the long run the selective set is the ball of the unadjusted radius in the metric of the conditional model, centered at the conditional maximum likelihood estimate (Theorem~\ref{thm:width} and Corollary~\ref{cor:ball}). Widening, in contrast, keeps the metric and enlarges the radius, and splitting uses the metric of the later observations alone. Theorems~\ref{thm:gain} to~\ref{thm:lower} have short proofs, which apply the chain rule for the Kullback--Leibler divergence, Jensen's inequality and Wald's identity in the model given the decision, and the longer arguments are those of Theorem~\ref{thm:mixture}(ii), Proposition~\ref{prop:shape}(iii) and Theorem~\ref{thm:width}.

The guarantee does not require the normal model with known variance. It holds in every model of the kind described above in which the selection probability can be computed. A design with binary responses, in which every quantity can be computed exactly, illustrates the results outside the normal model (Section~\ref{sec:binary}). For an unknown variance, the likelihood ratio of the part of the data that is invariant under changes of scale gives a selective e-process for the standardized effect, under rules based on interim $t$-statistics (Proposition~\ref{prop:variance}). For Student $t$ outcomes the excess over the boundary is bounded for every data sequence, and a symmetry of the outcomes can replace the parametric model (Section~\ref{sec:general}).

Conditioning on a selection event while using the information that selection leaves over was formalized by \citet{fithian2014optimal}, and the factor by which the conditional likelihood differs from the ordinary one is the selection adjustment of \citet{yekutieli2012adjusted}. \citet{chen2023optimal} study optimal conditional inference in adaptive experiments with one analysis at a data-dependent stopping time, and show that only the last batch of data can be used when the rule that chooses the target is unrestricted. In this sense, the gain $G$ can be interpreted as the value of knowing the rule. \citet{kivaranovic2021length} show that the equal-tailed conditional interval for a truncated normal mean has infinite expected length when the truncation set is bounded on one side, and \citet{hoff2025selective} that every interval with coverage given selection and the unselected data has infinite expected width for the best of several groups. In contrast, \citet{kivaranovic2024tight} show that the length is bounded when inference also uses data or randomization that were not used for selection, and that the intervals are then shorter than under sample splitting, whose tests \citet{fithian2014optimal} show to be usually inadmissible, and \citet{rasines2023splitting} compare data splitting with a randomization of the response, which applies to an arbitrary selection rule and allows for higher power. Proposition~\ref{prop:bounded} and Theorem~\ref{thm:gain} are sequential counterparts of these findings. In the literature on e-values, \citet{deroos2026rao} show that conditioning an e-variable on a statistic that is sufficient for the null and the alternative hypothesis together does not decrease its expected utility, for any concave utility. This result is related to the comparison with splitting in Theorem~\ref{thm:gain}. \citet{hao2026evalues} study e-variables for exponential families that condition on a sufficient statistic of the null hypothesis. The anytime-valid procedures that account for selection of which we are aware give marginal guarantees. \citet{xu2024post} control the false coverage rate of intervals for selected parameters, also when the intervals come from stopped confidence sequences, and \citet{toyoda2025sequential} do so for the parameters retained by a sequential screening procedure, whereas \citet{delapena2026mitigating} give a global test with control of the type I error together with a lower confidence sequence for the best true effect, which is not the effect of the selected arm. Coverage given an event is obtained by \citet{saha2026post} for a changepoint: their sets, which are reported at the time of a sequential detection, cover given that the detection is not a false alarm, and the level of the tests that they invert is lowered in proportion to the probability of that event when there is no change. \citet{brannath2026anytime} show that confirmatory adaptive designs based on conditional error functions are equivalent to tests based on sequential e-values. For fixed samples, \citet{perry2024infer} find in three examples that intervals that widen the classical interval symmetrically are often wider than alternatives based on conditioning or on randomization. \citet{goeman2024selection} show that for every method that selects and then controls an error rate conditionally on the selection there is a method on the full set of hypotheses, with unconditional control of that rate, that rejects at least as much. In Theorem~\ref{thm:compare}, we make this comparison explicit for the present problem, where the two approaches also differ in what they guarantee.

\section{Setting and the selective e-process}
\label{sec:setting}

\subsection{Model and selection rule}

We assume that subgroup $k$, for $k = 1, \ldots, K$, yields independent observations $X_{k1}, X_{k2}, \ldots$ with density $f_{\theta_k}$ with respect to a $\sigma$-finite measure that does not depend on the parameter. The parameter is real and ranges over an interval $\Theta$, the function $f_\theta(x)$ is jointly measurable in $x$ and $\theta$, and the densities have a common support. We call $\theta_k$ the effect in subgroup $k$. Our leading case is the normal model, in which the observations have the $N(\theta_k, 1)$ distribution and $\Theta$ is the real line. In this model each observation represents a standardized estimate of the treatment effect from a small block of patients, for example the difference between the outcomes of a treated and a control patient divided by its standard deviation. Thereby $\theta_k$ is an effect in standard-deviation units, and the variance is assumed to be known. In the normal model we let $S_{kt} = X_{k1} + \cdots + X_{kt}$ and $\thetahat_{kt} = S_{kt}/t$ denote the sum and the mean of the first $t$ observations, respectively, and we let $\Phi$ and $\phi$ denote the standard normal distribution function and density. The running example and all numerical results apart from those of Section~\ref{sec:binary} are in the normal model, and Section~\ref{sec:normal} has the results that we prove for this model only.

Selection takes place at $J \ge 1$ looks, at which every subgroup that is still enrolled has $m_1 < \cdots < m_J$ observations. At look $j$, a prespecified rule maps the data observed so far to the set $\Sel_j$ of subgroups that continue, with $\Sel_J \subseteq \cdots \subseteq \Sel_1$, and a subgroup that does not continue is not observed further. We call $\Dec = (\Sel_1, \ldots, \Sel_J)$ the decision, and we let $\Sel = \Sel_J$ denote the set of selected subgroups and $R$ the number of its elements. We write $\none = m_J$, and we call the last selection look the interim analysis, the first $\none$ observations of a subgroup its interim data and $\bar X_k = S_{k\none}/\none$ its interim mean. With one look the decision is the set $\Sel$, as in a two-stage design. We assume common look sizes only to simplify the notation. For subgroup $k$, we use $W_k$ to denote the interim data of the other subgroups, so that the decision is a function of $W_k$ and of the interim data of subgroup $k$. When the rule uses the data through statistics only, such as the means at the looks in the normal model, $W_k$ may consist of the other subgroups' statistics. After the interim analysis the selected subgroups accrue further observations and may be analyzed at any times. In the normal model the rules in common use compare interim means. Every subgroup whose interim $z$-statistic $\none^{1/2}\bar X_k$ is at least a cut-off $\ell$ continues, or a fixed number of subgroups with the largest interim means continue, of which the rule that picks the best subgroup is a case, or every subgroup within a margin of the best continues.

\begin{assumption}
\label{ass:independent}
\stmtAssumption
\end{assumption}

For a subgroup $k$ and a value $s$ of the decision in which $k$ is selected, we let $p_{ks}(\theta; w)$ denote the probability, given $W_k = w$, that the decision is $s$ when the subgroup has effect $\theta$. The procedure of this article requires this function. With one look it has a closed form in the normal model (Section~\ref{sec:normal-rules}), and for binary outcomes it is a binomial tail probability when a subgroup continues if it has at least a given number of responses. Except in Proposition~\ref{prop:validity} and Corollary~\ref{cor:fcr}, we fix a selected subgroup, the decision and the other subgroups' interim data, and drop the indices. A selection event is then an event $A$ that is determined by the interim data of the subgroup and has positive probability, and we let $p(\theta)$ denote its probability and $\psi = \log p$. By the common support, $p$ is positive on $\Theta$. Finally, we let $\Pr_\theta$ and $E_\theta$ refer to the law of the subgroup's observations given $W_k$, we let $\mathcal{F}_t$ denote the $\sigma$-field generated by the first $t$ of these observations, and we write $x^+ = \max(x, 0)$.

\subsection{Likelihood ratios, e-processes and the three procedures}

We let $\Lambda_t(\theta; \theta_0) = \prod_{i=1}^{t} f_\theta(X_i)/f_{\theta_0}(X_i)$ denote the likelihood ratio of $\theta$ against $\theta_0$ after $t$ observations, which in the normal model is $\exp\{(\theta - \theta_0)S_t - t(\theta^2 - \theta_0^2)/2\}$. Under $\theta_0$ this is a nonnegative martingale with mean one. The same holds for the mixture $M_t(\theta_0) = \int \Lambda_t(\theta; \theta_0)\,\nu_{\theta_0}(\dd\theta)$ for any probability measure $\nu_{\theta_0}$ on $\Theta$ that is chosen in advance, and we call the measures $\nu_{\theta_0}$, one for each hypothesized value, the mixing laws. By Ville's inequality, the unadjusted confidence sequence $\Cun_t = \{\theta_0 : M_t(\theta_0) < 1/\alpha\}$ covers $\theta$ at all times simultaneously with probability at least $1 - \alpha$, see \citet{robbins1970statistical} and \citet{howard2021time}. When $\Theta$ is the real line and $\nu_{\theta_0}$ is the law of $\theta_0 + \delta$ for a variable $\delta$ whose law $\nu$ does not depend on $\theta_0$, we say that the mixing law $\nu$ is centered at the hypothesized value, and then $M_t(\theta_0) = \int \Lambda_t(\theta_0 + \delta; \theta_0)\,\nu(\dd\delta)$. In the normal model we use the centered normal law with mean zero and variance $\rho$, for which $\Cun_t$ is the interval $\thetahat_t \pm w_t$ with the half-width $w_t = [\{2\log(1/\alpha) + \log(1 + t\rho)\}/(t\kappa_t)]^{1/2}$, where $\kappa_t = t\rho/(1 + t\rho)$ (Section~\ref{sec:normal-rules}). In all numerical work $\rho = 0.1$, so that the standard deviation $\rho^{1/2}$ is close to the effect $0.3$ of the examples.

For a selected subgroup this guarantee fails, and in the following we consider three procedures that restore a guarantee. The widened sequence is $\Cw_t = \{\theta_0 : M_t(\theta_0) < K/(\alpha R)\}$, which is the e-value Benjamini--Yekutieli procedure. The split sequence, defined for $t > \none$, is $\Csp_t = \{\theta_0 : \Msp_t(\theta_0) < 1/\alpha\}$, where $\Msp_t$ is the mixture computed from $X_{\none + 1}, \ldots, X_t$ alone. The third procedure has the guarantee of splitting and keeps part of the interim data, and we define it next.

\begin{definition}[Selective likelihood ratio and e-process]
\label{def:selective-eprocess}
For $t \ge \none$, the selective likelihood ratio is $\Lsel_t(\theta; \theta_0) = \Lambda_t(\theta; \theta_0)\,p(\theta_0)/p(\theta)$, the selective e-process is $\Msel_t(\theta_0) = \int \Lsel_t(\theta; \theta_0)\,\nu_{\theta_0}(\dd\theta)$, and the selective confidence sequence is $C_t = \{\theta_0 \in \Theta : \Msel_t(\theta_0) < 1/\alpha\}$. For subgroup $k$ and the realized decision $s$ they are computed with $p = p_{ks}(\cdot\,; W_k)$ and denoted by $C_{kt}$.
\end{definition}

The selective likelihood ratio is the ratio of the densities of the data given $A$. These densities are the ordinary densities restricted to $A$ and divided by $p(\theta)$. At the interim analysis we have $\Lambda_{\none}(\theta_1; \theta_0) = \{p(\theta_1)/p(\theta_0)\}\,\Lsel_{\none}(\theta_1; \theta_0)$, and the last factor has conditional mean one under $\theta_0$. Thus,
\begin{equation}
\label{eq:bias}
 E_{\theta_0}\{\Lambda_{\none}(\theta_1; \theta_0) \mid A\} = p(\theta_1)/p(\theta_0) .
\end{equation}
Among selected subgroups with effect $\theta_0$, the unadjusted likelihood ratio therefore has mean $p(\theta_1)/p(\theta_0)$ instead of one. For a rule that selects large interim means and $\theta_1 > \theta_0$ this mean exceeds one. It is the selection bias on the scale of evidence, and the selective likelihood ratio divides it out.

\begin{proposition}[Validity]
\label{prop:validity}
\stmtValidity
\end{proposition}

\begin{corollary}[False coverage rate]
\label{cor:fcr}
\stmtFCR
\end{corollary}

\begin{remark}
\label{rem:assumptions}
Proposition~\ref{prop:validity} holds for any selection rule and any number of looks, with $p_{ks}(\theta; w)$ the probability that the decision is $s$, and the same coverage holds given the selected set $\Sel$ alone, by summation over the decisions that end in this set. The independence in Assumption~\ref{ass:independent} identifies the conditional law of a subgroup's data given $W_k$. This identification fails when subgroups share control patients, and the selection probability is unknown when a common nuisance parameter is estimated from all subgroups. Moreover, the rule must be the one that was applied. If a decision may deviate from the rule, the conditional law is unknown, and of the three procedures only splitting and widening remain valid. The proof uses the model of a subgroup only through two facts: $\Lambda_t(\theta; \theta_0)$ is the density, on the $\sigma$-field of the data up to time $t$, of their law under $\theta$ with respect to that under $\theta_0$, and the selection event belongs to this $\sigma$-field at the interim analysis. Proposition~\ref{prop:validity} and Corollary~\ref{cor:fcr} thereby hold for any filtration on which the laws of the data of a subgroup depend on $\theta$ alone and are mutually absolutely continuous, with $\Lambda_t$ their likelihood ratios, in versions that are jointly measurable in $\theta$ and the data with respect to the $\sigma$-field of the filtration at time $t$, provided that the selection event belongs to the filtration at the interim analysis. The observations need not be independent, and the filtration may be smaller than that of the observations, as in Section~\ref{sec:general} for an unknown variance.
\end{remark}

\begin{remark}
\label{rem:guarantees}
Coverage at a random time follows from coverage at all times, whatever the time depends on. The widened procedure requires $E\{M_{kT}(\theta_k)\} \le 1$ at the reporting time $T$, which holds at stopping times of the filtration generated by all subgroups when their data streams are independent, as under Assumption~\ref{ass:independent}, but need not hold otherwise \citep{wang2025anytime}. The selective e-process has the same property conditionally on selection (Supplementary Material, Lemma~S5). The two guarantees are different, since the false coverage rate is an average over all trials and over the intervals reported in each, in which a trial without a reported interval counts as zero. A procedure can thereby control it even if the interval reported for one subgroup, given that this subgroup was selected, misses with probability far above $\alpha$, as in the examples of Section~\ref{sec:numerical}. More precisely, the widened sequence misses $\theta$, given $A$, with probability at most $\alpha B(\theta)R/K$, where $B(\theta) = \int p(\theta')\,\nu_\theta(\dd\theta')/p(\theta) \le 1/p(\theta)$ (Supplementary Material, Lemma~S6). Widening thus covers conditionally as well when $K/R \ge B(\theta)$, but not in general. Since $B(\theta) \le 1/p(\theta)$, the set $\{\theta_0 : M_t(\theta_0) < 1/\{\alpha p(\theta_0)\}\}$, which lowers the level at $\theta_0$ to $\alpha p(\theta_0)$, covers given $A$ as well, and this is how \citet{saha2026post} obtain their conditional coverage. The selective set is contained in it at every time and for every mixing law, since $p \le 1$ gives $\Msel_t(\theta_0) \ge p(\theta_0)M_t(\theta_0)$.
\end{remark}

\begin{remark}
\label{rem:fwer}
Guidance on confirmatory adaptive designs asks for control of the type I error probability \citep{fda2019adaptive,ich2025e20}. Given the decision, $R$ is fixed. By Proposition~\ref{prop:validity} and Bonferroni's inequality, the selective sequences of level $\alpha/R$ thereby cover the effects of all selected subgroups at all times with probability at least $1 - \alpha$ given the decision, and tests that reject when these sequences exclude the null values control the familywise error rate (Supplementary Material, Section~S2). When one subgroup is selected the level is unchanged. The unconditional counterpart is the unadjusted sequence of level $\alpha/K$ for every subgroup. Both thresholds are those of conditioning and widening multiplied by $R$, so that Theorem~\ref{thm:compare} applies to this pair with $\alpha/R$ in place of $\alpha$.
\end{remark}

\section{What conditioning keeps and what it costs}
\label{sec:theory}

\subsection{Gain over splitting and the budget of the interim evidence}
\label{sec:gain}

In this section, we fix a selected subgroup, the decision and the other subgroups' interim data. All statements are thereby conditional on these data, and results for a design follow by averaging over them. The selection event $A$ is then an event with positive probability that is determined by the interim data of the subgroup, and most results of this section use no more of it. We also fix two values $\theta_0 \ne \theta_1$ in $\Theta$, we let $\xi = \log\{f_{\theta_1}(X_1)/f_{\theta_0}(X_1)\}$, and we assume that $\KLone = E_{\theta_1}(\xi)$, the Kullback--Leibler divergence of the law of one observation under $\theta_0$ from that under $\theta_1$, is positive and finite. In the normal model $\KLone = \delta^2/2$ with $\delta = \theta_1 - \theta_0$, and we use two properties of $\psi$. First, $\none\theta + \psi'(\theta)$ and $\none + \psi''(\theta)$ are the conditional mean and variance of the interim sum $S_{\none}$ given $A$, respectively, so that $\psi'' > -\none$ (Supplementary Material, Lemma~S1). Second, under the rules of Section~\ref{sec:setting} the function $\psi$ is concave (Section~\ref{sec:normal-rules}).

\begin{theorem}[Gain over splitting and the budget of the interim evidence]
\label{thm:gain}
\stmtGain
\end{theorem}

\begin{figure}
\figurefile{\textwidth}{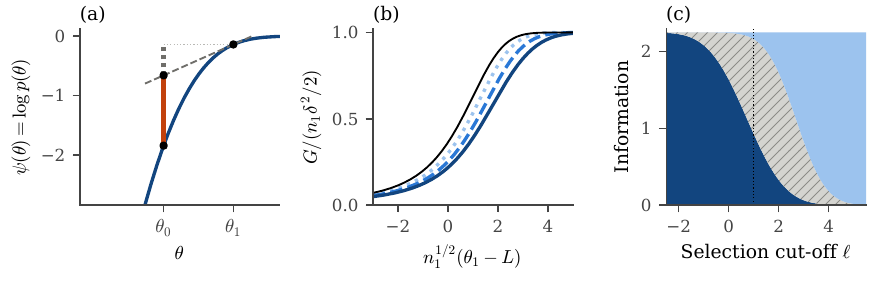}
\caption{Geometry of the gain. (a) The logarithm $\psi$ of the selection probability in the running example (solid curve) and its tangent at $\theta_1$ (dashes), with circles on both at $\theta_0$ and $\theta_1$. At $\theta_0$, the thick solid segment between them is the cost of conditioning, $\none\delta^2/2 - G$, and the thick dotted segment above it, up to the height $\psi(\theta_1)$ of the thin dotted line, is the rise $\delta\psi'(\theta_1)$ of the tangent. (b) Share $G/(\none\delta^2/2)$ of the interim evidence that conditioning keeps, for the event $\{\bar X > L\}$, against the standardized distance of the alternative from the selection limit, for $\none^{1/2}\delta = 1$ (dots), $2$ (dashes) and $3$ (thick solid). The thin solid curve is the limit as $\delta \to 0$, the Fisher information of the conditional interim model divided by $\none$. (c) The interim information $\none\delta^2/2$ of the running example against the cut-off $\ell$ of the rule $\none^{1/2}\bar X \ge \ell$, divided from bottom to top into the part kept when the subgroup is selected (dark), the information in the decision (hatched) and the part kept when it is not selected (light). The dotted line marks $\ell = 1$.}
\label{fig:gain}
\end{figure}

The split likelihood ratio starts from one at the interim analysis, whereas the selective likelihood ratio starts from $\Lsel_{\none}$, whose expected logarithm is $G$, and thereafter the two grow at the same rate. Part (iii) says that no e-variable for the conditional null hypothesis accumulates evidence faster on average. This is the optimality of likelihood ratios \citep{grunwald2024safe} in the conditional model. By (iv), in the normal model and for hypotheses that are close, $G$ is half their squared distance times the Fisher information that the conditional interim model carries about $\theta$, i.e.\ the leftover Fisher information of \citet{fithian2014optimal}. For the event $\{\bar X > L\}$ of one look, the ratio $G/(\none\delta^2/2)$ depends on the design only through $\none^{1/2}(\theta_0 - L)$ and $\none^{1/2}(\theta_1 - L)$. From Fig.~\ref{fig:gain}(b) we see that conditioning keeps nearly all of the interim evidence when the alternative lies well above the selection limit, and little of it when both hypotheses lie well below. As a running example, we consider the normal model with one look and the rule that continues a subgroup when its interim $z$-statistic is at least one, with $\none = 50$, $\theta_0 = 0$ and $\theta_1 = 0.3$. We then get $G = \numGain$, which is $\numGainShare\%$ of $\none\delta^2/2 = \numGainMax$. We explain panel (a) of the figure in Section~\ref{sec:geometry}.

The interim evidence also obeys an exact budget. By the chain rule for the Kullback--Leibler divergence, we have for every selection event with $p(\theta_1) < 1$
\begin{equation}
\label{eq:budget}
 \none\KLone = \kl\{p(\theta_1), p(\theta_0)\} + p(\theta_1)\,G + \{1 - p(\theta_1)\}\,G',
\end{equation}
where $\kl(x, y) = x\log(x/y) + (1 - x)\log\{(1 - x)/(1 - y)\}$ and $G'$ is the corresponding divergence given the complement of $A$. The first term is the evidence in the event $A$ itself, which a procedure that conditions on the decision cannot use, and the other two terms are the gains given $A$ and given its complement, weighted by their probabilities under $\theta_1$. Part (v) of Theorem~\ref{thm:gain} is the form of this budget for the decisions of a design. The evidence in the observations that a subgroup yields up to the interim analysis is the evidence in the decision plus the evidence that remains given each decision, averaged over the decisions. With one look the subgroup yields $\none$ observations whatever the decision, and if the decision then takes two values, given the other subgroups' interim data, (v) is \eqref{eq:budget}. With several looks \eqref{eq:budget} remains an identity, but the complement of $A$ then comprises the decisions in which the subgroup was dropped earlier, and its left-hand side refers to the first $\none$ observations of the model, of which such a subgroup yields only a part, whereas (v) counts the observations that are made. Both identities are counterparts, for the Kullback--Leibler divergence, of the decomposition of the Fisher information of \citet[equation~(21)]{fithian2014optimal}, by which the information that is left after selection is on average the information in the data minus that in the selection, and \citet{tarima2024cost} give this decomposition for adaptive designs with several decisions at an interim analysis. In the running example the three parts of \eqref{eq:budget} are $\numGeoBudgetDecision\%$, $\numGeoBudgetSelected\%$ and $\numGeoBudgetRest\%$ of the total, respectively, and Fig.~\ref{fig:gain}(c) shows how they change with the cut-off.

\subsection{Conditioning versus widening}
\label{sec:compare}

\begin{proposition}[Representation]
\label{prop:representation}
\stmtRepresentation
\end{proposition}

\begin{figure}
\figurefile{\textwidth}{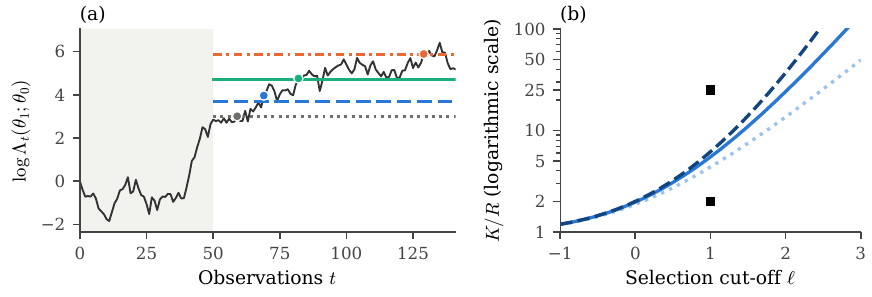}
\caption{(a) The logarithm of the likelihood ratio of $\theta_1 = 0.3$ against $\theta_0 = 0$ for one simulated selected subgroup of the running example (thin solid path), and the levels at which four tests reject: $\log(1/\alpha)$ for the unadjusted test (dots), and levels higher by $\log(K/R)$, with $K/R = 2$, for the widened test (dashes), by $\log\{p(\theta_1)/p(\theta_0)\}$ for the selective test (solid), and by the interim value of the walk for the split test (dot-dash). The shaded area covers the interim data, and circles mark the stopping times. The Supplementary Material describes how the path was chosen (Section~S10). (b) The rule of Theorem~\ref{thm:compare}(i) for the threshold rule $\none^{1/2}\bar X \ge \ell$ and $\theta_0 = 0$: conditioning stops no later than widening when $K/R$ lies above the curve $p(\theta_1)/p(\theta_0)$, shown for $\none^{1/2}\theta_1 = 1.5$ (dots), $2.12$ (solid), the value of the running example, and $3$ (dashes). The squares mark $K/R = 2$ and $K/R = 25$ in the running example. The vertical axis is logarithmic.}
\label{fig:boundaries}
\end{figure}

Part (i) is the central comparison. For a fixed alternative, the three procedures monitor the same likelihood ratio and differ only in the threshold. The widened test raises the threshold $1/\alpha$ by the factor $K/R$ and the selective test raises it by $p(\theta_1)/p(\theta_0)$. The split test divides $\Lambda_t$ by $\Lambda_{\none}$ and thereby raises the threshold by the interim likelihood ratio itself. On the logarithmic scale, we thus have one random walk and three horizontal levels, see Fig.~\ref{fig:boundaries}(a). Part (ii) says that the selective mixture is a Bayes factor, in which the unadjusted Bayes factor of the mixing law against $\theta_0$ is corrected by $p(\theta_0)$ times the posterior expectation of $1/p$. The result is the Bayes factor formed from the selection-adjusted likelihood of \citet{yekutieli2012adjusted}, with the prior left unadjusted. By (iii), up to a factor that tends to one at the rate $1/t$, $\Msel_t(\theta_0)$ equals $M_t(\theta_0)\,p(\theta_0)/p(\mu_t)$, so that the mixture behaves like the test against the posterior mean $\mu_t$. We use (ii) with the normal law of (iii) in all computations (Supplementary Material, Section~S10).

\begin{theorem}[Conditioning versus widening and splitting]
\label{thm:compare}
\stmtCompare
\end{theorem}

By (i), the price of the conditional guarantee relative to widening is the difference between two thresholds, i.e.\ $\log\{p(\theta_1)/p(\theta_0)\} - \log(K/R)$ on the logarithmic scale, and it can have either sign, see Fig.~\ref{fig:boundaries}(b). In the running example we have $p(0) = \numPzero$ and $p(0.3) = \numPone$, which gives a ratio of $\numSelRatio$. Conditioning thereby stops earlier only when $K/R$ exceeds $\numSelRatio$. The comparison holds trial by trial, since $R$ is random under a threshold rule and the selection limits, and with them the first factor, are random under a rank-based rule. For a design we therefore compare the averages of the two logarithms (Supplementary Material, Table~S20). By (ii), a unit of logarithmic threshold costs $1/\KLone$ observations on average, which in the normal model is $2/\delta^2$, or $\numPerUnit$ when $\delta = 0.3$. The expected difference between widening and conditioning is $(1/\KLone)[\log(K/R) - \log\{p(\theta_1)/p(\theta_0)\}]$ plus a difference of two excesses. Correspondingly, the expected difference between splitting and conditioning is $G/\KLone$ plus such a difference, and the first term is $\numSavedSplit$ observations in the running example. One should note two limitations of the comparison. First, it is a comparison of efficiency between procedures with different guarantees, as discussed in Remark~\ref{rem:guarantees}. Second, the choice must be made at the design stage, from the anticipated values of the two factors, since choosing the procedure after observing which factor is smaller at the interim analysis is a different procedure, and we have not established its validity. In the Supplementary Material, we give a valid combination of the two procedures (Proposition~S1).

\subsection{The price of conditional validity}
\label{sec:lower-bound}

\begin{theorem}[Lower bound and attainment]
\label{thm:lower}
\stmtLower
\end{theorem}

A confidence sequence with coverage $1 - \alpha$ given $A$ yields the test that rejects $\theta_0$ when it is first excluded. The bound thereby applies to every procedure whose coverage holds given the decision and $W_k$, as in Proposition~\ref{prop:validity}, including procedures that use a randomization that is independent of the data and whose law does not depend on $\theta$. It says that such a procedure behaves at best like a sequential probability ratio test that starts with the evidence $G$ in hand. For an event of probability one, i.e.\ without selection, $G = \none\KLone$, and the theorem then gives the classical bound $\kl(1 - \beta, \alpha)/\KLone$ for the expected number of observations of a sequential test, which follows from Wald's identity \citep[Lemma~1]{kaufmann2016complexity}. Selection enters the bound through $G$ alone. Under a rank-based rule, a procedure that is valid given the decision alone is not covered, and it can stop before the bound when the effects of the other subgroups are known. When its level has to hold whatever these effects, and it uses the other subgroups through their interim data only, the bound with $G$ replaced by its average over these data holds up to a term that does not vanish in general. In an example with two normal subgroups this term amounted to $\numDecOnlyResidualObs$ observations for an alternative above the null value and to $\numDecOnlyRevResidualObs$ observations in more than a thousand for an alternative below it, and in the second case a test of this kind stopped before the averaged bound (Supplementary Material, Section~S5). For a test of power one, the bound is $(1/\KLone)\{\log(1/\alpha) - G\}^+$ observations after the interim analysis. For a power $1 - \beta$ below one the bound is smaller where it is positive, since $\kl(1 - \beta, \alpha) < \log(1/\alpha)$ when $\beta > 0$, and the numbers that we report are for power one unless stated otherwise. The selective test against $\theta_1$ exceeds the bound for power one by the excess over the boundary, and by Theorem~\ref{thm:compare}(iii), which rests on the inequality of \citet{lorden1970excess}, the expectation of the excess does not grow as $\alpha \to 0$ for fixed hypotheses and a fixed selection event when $c_\xi$ is finite, as it is in the normal model. The next result shows that the factor $p(\theta_1)/p(\theta_0)$ of the selective test is the smallest constant for which the likelihood ratio remains an e-process given $A$, and that a single test of level $\alpha$ can lower the threshold by at most the expected excess over the lowered threshold.

\begin{corollary}[Thresholds that are valid given the decision]
\label{cor:threshold}
\stmtThresholdShort
\end{corollary}

The unadjusted test and the three tests of Theorem~\ref{thm:compare} differ in the factor $H$ only. Here a constant is a factor that depends on the decision and the other subgroups' interim data only, and validity is validity given both, as in Theorem~\ref{thm:lower}. By (i), a factor is valid in the calculus of e-values, i.e.\ at every bounded stopping time, when the harmonic mean of $H$ under the alternative given selection is at least $p(\theta_1)/p(\theta_0)$. The selective factor is thereby the smallest valid constant, and it is the only valid factor whose expected logarithm is as small as $\log\{p(\theta_1)/p(\theta_0)\}$, whereas the split factor exceeds this value by $G$ and a valid widened factor by $\log(K/R) - \log\{p(\theta_1)/p(\theta_0)\}$. In particular, widening stops earlier than conditioning only when $K/R$ is not a valid factor. The selective test is nevertheless not the earliest test of level $\alpha$ of this kind, since a test stops with an excess over its threshold. By (ii), the level of a single test is below the bound of Ville's inequality by the factor $E_{\theta_1}[\exp\{-O(b)\} \mid A]$, so that a factor below $p(\theta_1)/p(\theta_0)$ can have level $\alpha$. Without selection, \citet{fischer2026improving} use this slack to improve the sequential probability ratio test, by truncating the likelihood ratio so that it does not exceed its threshold. When $\xi$ has no atoms and finite second moments, this factor tends, as $\alpha \to 0$, to a constant $\gamma$ of \citet[Theorem~5]{lorden1977nearly}, which is the same with and without selection, so that in this limit conditioning multiplies the smallest factor with level $\alpha$ by $p(\theta_1)/p(\theta_0)$. In the normal model $\gamma = \gamma(\delta) = 2\delta^{-2}\exp\{-2\sum_{n \ge 1} n^{-1}\Phi(-|\delta|\,n^{1/2}/2)\}$. When $\xi$ has atoms, as for binary outcomes, the level of the test jumps as a function of its threshold, and a smallest threshold with level $\alpha$ need not exist. In the running example at $\alpha = 0.05$, the level given $A$ is $\numThrLevelUnadj\%$ for the unadjusted test and $\numThrLevelWidenTwo\%$ for the widened test with $K/R = 2$, against $\numThrLevelSel\%$ for the selective test, and the smallest factor with level $\alpha$ is $\numThrFactor$, against the selective factor $\numSelRatio$. The test with this factor needs $\numThrJensenObs$ observations more than the bound of Theorem~\ref{thm:lower}, against $\numExcessObs$ for the selective test (Supplementary Material, Section~S5 and Table~S21).

\section{Exponential families}
\label{sec:expfam}

\subsection{The conditional model}
\label{sec:condmodel}

In this section, the family of Section~\ref{sec:setting} is an exponential family. More precisely, $f_\theta(x) = \exp\{\theta u(x) - \omega(\theta)\}$ with respect to a $\sigma$-finite measure, for a measurable real function $u$ that is not constant almost everywhere with respect to this measure, and $\Theta$ is an open interval on which the cumulant function $\omega$ is finite. We let $S_t = u(X_1) + \cdots + u(X_t)$, so that $\Lambda_t(\theta; \theta_0) = \exp[(\theta - \theta_0)S_t - t\{\omega(\theta) - \omega(\theta_0)\}]$ and, with $\delta = \theta_1 - \theta_0$, $\KLone = \omega(\theta_0) - \omega(\theta_1) + \delta\omega'(\theta_1)$. The normal model is the case $u(x) = x$ and $\omega(\theta) = \theta^2/2$, in which $S_t$ is the sum of the observations as in Section~\ref{sec:setting}. Binary responses, with $\theta$ the logarithm of the odds and $\omega(\theta) = \log\{1 + \exp(\theta)\}$, are a further case, which Section~\ref{sec:binary} illustrates. \citet[equations~(23) and~(24)]{fithian2014optimal} state that the laws of an exponential family given a selection event form an exponential family with the same natural parameter and sufficient statistic. The following lemma writes this for the data of a subgroup up to any time after the interim analysis and gives the consequences for the gain.

\begin{lemma}[The conditional model]
\label{lem:condmodel}
\stmtCondModel
\end{lemma}

By (i), selection adds the function $\psi$ to the cumulant function of the data, and $\psi''$ is the change that conditioning on $A$ makes to the variance of the interim sum. Thereby $\psi$ is concave exactly where conditioning does not increase this variance. By (ii), the gain is the Bregman divergence of the cumulant function $\none\omega + \psi$ of the conditional interim model, and in the normal model (i) and (ii) give the formulae of Theorem~\ref{thm:gain}. Two properties of the normal model do not carry over. The gain can be zero, since $S_{\none}$ can be constant on $A$, as for binary outcomes and the event that all interim outcomes are successes. The gain can equal $\none\KLone$ although $p$ is not constant, as for exponentially distributed outcomes, $\none = 1$ and the event that the first outcome exceeds a given value, for which $\psi$ is linear. Moreover, we give no general condition for a concave $\psi$ outside the normal model. It is concave in particular cases, such as the last one, and it need not be concave: in the normal model it is not for the event that the interim mean lies outside an interval (Supplementary Material, Section~S3).

\subsection{A geometric interpretation}
\label{sec:geometry}

The results on the gain have a common geometric source. Given $A$, the first $t \ge \none$ observations form an exponential family in $\theta$ with sufficient statistic $S_t$ and potential, or cumulant function, $t\omega(\theta) + \psi(\theta)$, which in the normal model is $t\theta^2/2 + \psi(\theta)$. Selection thus adds the function $\psi$ to the potential of the model. A potential defines a divergence, a metric and two coordinate systems, and these are the basic objects of the geometry of exponential families, see \citet{efron1978geometry} and \citet{amari2016information}.

The Kullback--Leibler divergence of an exponential family is the gap between its potential and a tangent to it. For the interim model this is the first expression of Lemma~\ref{lem:condmodel}(ii),
\begin{equation}
\label{eq:tangent}
 G = \none\KLone + \delta\psi'(\theta_1) - \{\psi(\theta_1) - \psi(\theta_0)\} .
\end{equation}
The first term of \eqref{eq:tangent} is the evidence in the interim data without selection. The second term is what selection adds to the expected logarithm of the likelihood ratio. It is the rise of the tangent to $\psi$ at $\theta_1$ over the distance $\delta$. When the rule favors large values of $S_{\none}$ and $\theta_1 > \theta_0$ it is positive, and it then represents the optimism of a selected sample. The third term is what the correction removes, i.e.\ the logarithm of the factor in \eqref{eq:bias}, and it is the rise of $\psi$ itself. When $\psi$ is concave, the correction removes more than selection added, whatever the sign of $\delta$. The difference is the vertical gap at $\theta_0$ between the tangent and the graph of $\psi$, and this gap is the cost of conditioning, see Fig.~\ref{fig:gain}(a). In the running example the three terms are $\numGainMax$, $\numGeoTangent$ and $\numGeoChord$, respectively, and the cost is $\numGeoCost$.

The metric is the second derivative of the potential, i.e.\ the Fisher information $i_t(\theta) = t\omega''(\theta) + \psi''(\theta)$ of the conditional model, which is $t + \psi''(\theta)$ in the normal model. It is at least $(t - \none)\omega''(\theta)$, and at most $t\omega''(\theta)$ where $\psi$ is concave. Selection then shrinks the distances between parameter values, by an amount that depends on where they lie relative to the selection limit. Moreover, by Lemma~\ref{lem:condmodel}(ii), for close hypotheses $G$ is half their squared distance in the metric $i_{\none}$ of the interim model. This is the curve for $\delta \to 0$ in Fig.~\ref{fig:gain}(b). The second coordinate system is the expectation parameter $E_\theta(S_t \mid A)/t = \omega'(\theta) + \psi'(\theta)/t$, which differs from that of the model without selection by the selection bias of the mean. Correspondingly, the conditional maximum likelihood estimate $\tilde\theta_t$ is the value of $\theta$ whose expectation parameter is the observed mean $S_t/t$. Such a value need not exist: for binary outcomes it does not when $t > \none$ and all outcomes are equal.

\begin{remark}
\label{rem:fixed}
Let the mixing law be one law $\pi$ on $\Theta$ for every hypothesized value. Then $\Msel_t(\theta_0)$ is the average with respect to $\pi$ of the likelihood of the data given $A$, divided by this likelihood at $\theta_0$. In an exponential family $\log \Msel_t(\theta_0)$ equals $t\omega(\theta_0) + \psi(\theta_0) - \theta_0 S_t$ plus a term that is free of $\theta_0$, a convex function by Lemma~\ref{lem:condmodel}, so that $C_t$ is an interval for every selection event, every number of looks and every $t \ge \none$, as in Theorem~1 of \citet{lai1976confidence} and Section~2.3 of \citet{cortinovis2026confidence} without selection. For one hypothesized value the two constructions agree when $\pi$ is the centered law placed at this value, and otherwise they differ. The set depends on where $\pi$ is placed. In the normal model without selection and for a normal law $\pi$ with mean $c$ and variance $\rho$, it is the interval about $\thetahat_t$ with the squared half-width $w_t^2 + \{(\thetahat_t - c)^2 - w_t^2\}/(1 + t\rho)$, where $w_t$ is the half-width of the unadjusted set (Section~\ref{sec:setting}). It is thereby not carried along by a translation of the data, and its length increases without bound as $\thetahat_t$ moves away from $c$ (Supplementary Material, Section~S3). The results of Section~\ref{sec:normal} and the numerical results apart from those of Section~\ref{sec:binary} are for the centered law.
\end{remark}

\section{The normal model}
\label{sec:normal}

\subsection{Selection rules and the normal mixing law}
\label{sec:normal-rules}

In this section, the observations have the $N(\theta, 1)$ distribution. This is the exponential family of Section~\ref{sec:expfam} with $u(x) = x$ and $\omega(\theta) = \theta^2/2$, so that $\KLone = \delta^2/2$, and by Lemma~\ref{lem:condmodel} the interim sum has mean $\none\theta + \psi'(\theta)$ and variance $\none + \psi''(\theta)$ given $A$. The results of this section use the form of the selection event through the following assumption, or through the concavity of $\psi$ that it implies.

\begin{assumption}
\label{ass:interval}
\stmtAssumptionIntervals
\end{assumption}

With one look the assumption says that the set of values of the interim mean that give the decision $s$ is an interval (Supplementary Material, Fig.~S1). It holds for the rules of Section~\ref{sec:setting}. If every subgroup with $\none^{1/2}\bar X_k \ge \ell$ continues, the interval for a selected subgroup is $[\ell/\none^{1/2}, \infty)$. If a fixed number of subgroups with the largest interim means continue, the interval is $(L, \infty)$ with $L$ the largest interim mean of a subgroup that does not continue. A rule that selects every subgroup within a margin of the best gives intervals that are bounded on both sides when more than one subgroup continues. With several looks, the assumption holds when a rule of one of these kinds is applied at each look to the current means of the subgroups that are still enrolled, with cut-offs, numbers or margins that may differ between the looks. \citet[Corollary~3]{li2026unbiased} derive conditionally unbiased estimators for the individual selected subgroups under the same condition for one look. With one look,
\[
 p_{ks}(\theta; w) = \Phi[\none^{1/2}\{U_{ks1}(w) - \theta\}] - \Phi[\none^{1/2}\{L_{ks1}(w) - \theta\}] ,
\]
and with the indices dropped $A = \{L < \bar X < U\}$. With several looks, $p_{ks}(\theta; w)$ is the probability that the means of a normal random walk at the looks lie in $J$ given intervals, and it is computed by the recursive numerical integration used for group sequential boundaries. Under Assumption~\ref{ass:interval} the function $\psi$ is concave, by a theorem of Pr\'ekopa on integrals of logarithmically concave functions \citep[Theorem~3.3]{saumard2014log}, and $p$ is nondecreasing when no interval has a finite upper end-point (Supplementary Material, Proposition~S2).

The mixing laws of this section are centered at the hypothesized value. For the normal law with mean zero and variance $\rho$ we have $M_t(\theta_0) = (1 + t\rho)^{-1/2}\exp\{t\kappa_t(\thetahat_t - \theta_0)^2/2\}$ with $\kappa_t = t\rho/(1 + t\rho)$, and $\Cun_t$ is the interval $\thetahat_t \pm w_t$ of Section~\ref{sec:setting}, which is the confidence sequence of \citet[equation~(26)]{robbins1970statistical} with $m = 1/\rho$ and $a^2 = 2\log(1/\alpha)$ in his notation.

\subsection{The price of not knowing the alternative}
\label{sec:mixture}

The selective confidence sequence uses the mixture and not $\theta_1$. The next theorem gives the price of this, and shows that no test with power one against every alternative avoids it on average over the alternatives as $\alpha \to 0$.

\begin{theorem}[The selective confidence sequence]
\label{thm:mixture}
\stmtMixture
\end{theorem}

The quantity $\Delta_\tau(\theta)$ in (ii) is the expected evidence at the stopping time, $E_\theta\{\log \Lsel_\tau(\theta; \theta_0) \mid A\}$, in excess of $\log(1/\alpha)$. By (ii), at every level its average over the alternatives is at least half the expected logarithm of $1 + \rho_w(\tau - \none)$, which is a lower bound for the information that the data carry about the alternative. This is the price of not knowing the alternative. When the weight law is the mixing law, the average excess of the selective sequence equals this bound plus the overshoot of the mixture over its threshold and a slack of the bound. In the running example the bound is $\numAvgShareFive\%$ of the average excess at $\alpha = 0.05$ and $\numAvgShareOne\%$ at $\alpha = 0.01$, and the difference is $\numAvgDiffFive$ and $\numAvgDiffOne$ units of evidence, about half of it from alternatives so far from $\theta_0$ that the interim data alone exclude it (Supplementary Material, Table~S14). As $\alpha \to 0$ the bound grows like $\log\log(1/\alpha)/2$, and by (i) the selective sequence attains the bound of Theorem~\ref{thm:lower} up to this term and an amount of evidence that is bounded in $\alpha$, and thereby to first order. The constant $C_1$ is $\numMixConst$ in the running example, against a simulated remainder of $\numMixRemEvMin$ to $\numMixRemEvMax$ (Supplementary Material, Table~S13). The statement concerns the average and cannot hold at every alternative, since a mixing law with an atom at $\theta_1 - \theta_0$ gives a sequence with power one against every alternative and a bounded excess at $\theta_1$. Without selection, asymptotic formulae for the expected sample size of mixture tests of power one and the almost optimality of mixture stopping rules are classical \citep{pollak1975approximations,pollak1978optimality}. Here the same price is paid relative to the bound with $G$.

\subsection{Shape of the confidence set}
\label{sec:shape}

\begin{proposition}[Monotonicity, interval and upper limit]
\label{prop:shape}
\stmtShape
\end{proposition}

By (ii), we can bracket the limits of the convex hull of $C_t$ by solving two monotone equations, reporting the hull costs nothing in coverage, and the set is bounded as soon as one observation has followed the interim analysis. By (iii), the set is an interval from $1/\rho$ observations after the interim analysis onward, and with one look it is an interval at every time. Shortly after the interim analysis the logarithm of the mixture is in general not convex, but with one look it decreases to its minimum and increases afterwards, so that the two limits of the set are the two solutions of one equation. The proof rests on a property of normal laws truncated to an interval, namely that their skewness decreases as the mean of the normal law increases, and stays below two in absolute value (Supplementary Material, Section~S6). With several looks we do not know whether the set is an interval during these first $1/\rho$ observations. The question comes from centering the mixing law at the hypothesized value, and it does not arise for a mixing law that does not move (Remark~\ref{rem:fixed}). Part (i) and, for a centered mixing law, part (ii) apart from the boundedness hold in every exponential family whose parameter set is the real line, by Lemma~\ref{lem:condmodel}(iii), with monotonicity in the weak sense at $t = \none$ and in the strict sense for $t > \none$. Part (iv) is the correction for the optimism that selection induces. More precisely, under Assumption~\ref{ass:interval}, a rule that selects large means at every look and a symmetric mixing law, the selective upper limit is at or below the unadjusted one for every data sequence. No such ordering holds for the lower limit, where the selective limit is typically the lower one, and conditioning thereby moves the interval down.

\begin{proposition}[Boundedness at and after selection]
\label{prop:bounded}
\stmtBounded
\end{proposition}

The quantity $z$ is the margin, in standard errors, by which the subgroup passed selection. By (i), the tails of the mixing law decide what the interim data alone can say about large negative effects (Supplementary Material, Fig.~S2(a)). Under the normal law, a subgroup that passed with a margin below $z^*$ has a set that is unbounded below, where $z^*$ is $\numZstar$ for $\none = 50$, $\rho = 0.1$ and $\alpha = 0.05$. A mixing law whose upper tail has no exponential moments, such as a Cauchy law, always gives a finite lower limit, which however recedes as the margin decreases (Supplementary Material, Table~S6). In the running example, the probability in (ii) is $\numUnbThrTrue\%$ for a selected subgroup with effect $0.3$ and $\numUnbThrNull\%$ for one without effect. By (iii), the first observation after the interim analysis removes the problem, for every mixing law that charges both half-lines.

\subsection{Long-run behavior}
\label{sec:longrun}

\begin{theorem}[Long-run behavior]
\label{thm:width}
\stmtWidth
\end{theorem}

The theorem describes the selective interval as the unadjusted interval after two corrections. The first correction is a shift by $-\psi'(\thetahat_t)/t$. Since $E_\theta(\thetahat_t \mid A) - \theta = \psi'(\theta)/t$ exactly, the interval is centered at the mean corrected for its selection bias. The second correction concerns the width. The selective sequence has asymptotically the half-width that the unadjusted sequence would have with $t + \psi''(\thetahat_t)$ observations. Conditioning thus costs the information of $-\psi''$ observations, which is fewer than the $\none$ observations that splitting discards, and in the running example we have $-\psi''(0.3) = \numInfoLoss$.

In the geometry of Section~\ref{sec:geometry}, the theorem takes the following form.

\begin{corollary}[The selective set as a ball in the conditional metric]
\label{cor:ball}
\stmtBall
\end{corollary}

The unadjusted set is $\{\theta : t^{1/2}|\theta - \thetahat_t| < r_t\}$, i.e.\ the ball of radius $r_t$ about the maximum likelihood estimate in the Fisher metric of the model without selection, where the information is $t$. By the corollary, the selective set is in the long run the ball of the same radius about the conditional maximum likelihood estimate in the metric of the conditional model. The three procedures therefore change different things. Conditioning changes the geometry and keeps the radius. Splitting has the form of the unadjusted set in the metric $t - \none$ of the later observations, with a radius $r_{t - \none}$ that is asymptotically the same. Widening keeps the geometry of the model without selection and enlarges the radius, and its squared radius is $r_t^2 + 2\log(K/R)/\kappa_t$. Since the information lost by conditioning stays below $\none$, whereas $2\log(K/R)$ is added to a squared radius of order $\log t$, the penalty of widening relative to the width of the unadjusted set is the largest of the three for large $t$ when $R < K$. The convergence in Theorem~\ref{thm:width} and Corollary~\ref{cor:ball} is logarithmic. In the running example, the limits of the ball differ from the exact limits by $\numGeoBallEarly\%$ of the half-width at $100$ observations and by $\numGeoBallMid\%$ at $1{,}000$ observations (Supplementary Material, Table~S5).

The Supplementary Material shows the metric, the two coordinate systems and the sets in the running example (Fig.~S5 and Table~S10).

\section{Unknown variance and other models}
\label{sec:general}

In the normal model the variance is assumed to be known. We now let the observations of a subgroup be normal with unknown mean $\mu$ and unknown standard deviation $\sigma$, and we consider the standardized effect $\theta = \mu/\sigma$, which is the parameter of the earlier sections when $\sigma = 1$. A rule based on the $t$-statistics of the subgroups at the selection looks does not change when the observations of a subgroup are multiplied by a positive constant. For such rules the argument of Proposition~\ref{prop:validity} applies to the part of the data that is invariant under changes of scale, whose law depends on $\theta$ only, which is the case of a smaller filtration of Remark~\ref{rem:assumptions}. The likelihood ratio of this part is the scale-invariant likelihood ratio of the sequential $t$-test, which \citet[Section~5]{lai1976confidence} derived as a likelihood ratio martingale from the density of the maximal invariant under changes of scale, and which \citet{wang2025ttests} show to be a nonnegative martingale with respect to the scale-invariant filtration. The proposition adds that a scale-invariant selection event belongs to this filtration at the interim analysis, so that the correction of Definition~\ref{def:selective-eprocess} applies, and it gives the selection probability.

\begin{proposition}[Unknown variance]
\label{prop:variance}
\stmtVariance
\end{proposition}

By (i), the selective sequence for the standardized effect has the guarantee of Proposition~\ref{prop:validity} whatever the variances, whereas the sequence of the normal model with the variance replaced by an estimate has no such guarantee. The statistic $R_t$ is an increasing function of the $t$-statistic of the first $t$ observations, and $h_t$ is a one-dimensional integral. In the running example with the rule applied to the interim $t$-statistic, a selected subgroup with $\theta = 0.3$ excludes zero after $\numVarCondObsOne$ observations on average, which is $\numVarCostObsOne$ observations more than for the sequence that knows the variance, and $\numVarCostObsStrict$ more under the cut-off $2.326$, and a selected subgroup without effect was excluded at some look within $600$ observations with probability $\numVarMissSelOne\%$ (Supplementary Material, Table~S15). Three limits remain. The sequence concerns the standardized effect. The hypothesis of no effect is the same for the mean, and a confidence sequence for the mean with the guarantee given the decision follows from a joint sequence for the mean and the standard deviation, but in our example its sets were narrower than those of splitting, whose guarantee needs no correction, only shortly after the interim analysis (Supplementary Material, Section~S9 and Table~S19). The increments of $\log \Linv_t$ are not independent, so that the results of Section~\ref{sec:theory} on expected stopping times do not apply as they stand. Finally, the stopped value of the process is an e-variable only for stopping times of the scale-invariant filtration, whereas coverage at all times holds whatever the reporting time (Supplementary Material, Section~S9).

The Student $t$ location family with known degrees of freedom and scale is a case of the model of Section~\ref{sec:setting}. A single observation changes the logarithm of the likelihood ratio by at most a constant, and the selective test thereby exceeds the lower bound by at most a constant number of observations and the contribution of the interim analysis, without an appeal to the inequality of \citet{lorden1970excess} (Supplementary Material, Proposition~S3). Conditioning requires the probability of selection under each hypothesized effect, which a nonparametric class of distributions does not in general determine, whereas splitting and widening can be combined with nonparametric sequences. A symmetry of the outcomes can replace the parametric model. By changing the signs of the deviations of the interim observations from a hypothesized value we get a selective e-process that is valid for independent outcomes that are symmetric about the effect, whatever their shape, moments and scale (Supplementary Material, Proposition~S5). The Supplementary Material has these results with their proofs and numerical results for Student $t$ outcomes and for the sign-flip sequence (Sections~S9 and~S11).

\input{sec_numerical}

\section{Discussion}
\label{sec:discussion}

Coverage of a selected effect at every time, given the decision and the other subgroups' interim data, has a price, and for a model with one parameter and a prespecified rule the results of Section~\ref{sec:theory} determine it. Of the interim evidence, a procedure with this guarantee keeps at most $G$, if it has power one it does not reach a conclusion before the bound of Theorem~\ref{thm:lower} in expectation, and for normal outcomes the selective sequence attains this bound up to the terms of Theorem~\ref{thm:mixture}. Whether the guarantee is worth its price depends on the design. Under strict selection the unadjusted and the widened sequence can miss the effect of a selected subgroup with probability above the nominal level, and with $50$ subgroups conditioning was also faster than widening unless the interim analysis was late. With two to four subgroups and a rank-based rule it differed from widening by at most $\numCloseMax$ observations in either direction in the fourteen designs, in which one of these subgroups has the effect, but it needed $\numSensWidenSlowest$ observations more than widening for the better of two subgroups when both had the effect, and under a lenient threshold rule with few subgroups it was clearly slower. In two two-stage designs of realistic size no sequence missed given a decision with probability above the nominal level. Under the mild rule of the first, conditioning gave wider sets than widening, and under the rule of the second, which continues the best of four subgroups, sets of the same width when no subgroup had an effect, whereas its final set excluded zero less often than that of widening when all four subgroups had the effect. In a third design of this size, in which a subpopulation continues only on a significant interim result, the unadjusted and the widened sequence missed the effect of a subpopulation without effect that continued alone with probability $\numSigNullOneEverUnadj\%$ and $\numSigNullOneEverWiden\%$ at some look, when it was monitored after every observation, and with probability $\numSigNullOneFinalUnadj\%$ and $\numSigNullOneFinalWiden\%$ at the final analysis alone. This decision had probability $\numSigNullOneProb\%$ when neither subpopulation had an effect, and conditioning paid for its guarantee with wider sets than widening and with a final set that excluded zero with probability $\numSigRightZeroCond\%$, against $\numSigRightZeroWiden\%$, when the subpopulation with the effect continued alone. In the running example a design with one final analysis reached the powers $80\%$ and $90\%$ with fewer observations than any of the sequences, although the unadjusted sequence, which can stop early, needed $\numFixMeanOneUnadj$ observations on average, against the $\numFixTotalOneNinety$ of the design with power $90\%$. The most powerful test with one final analysis whose level holds given the decision needed $\numFixCondTotalOneEighty$ and $\numFixCondTotalOneNinety$ observations for these powers. In such designs the merit of conditioning is the guarantee and the correction of the upper limit, and not a shorter trial or a shorter interval.

The procedure depends on four assumptions that restrict its use. First, the selection rule must be prespecified and followed. This excludes decisions that a monitoring committee may modify, whereas the draft guideline on adaptive designs \citep[Section~4.3]{ich2025e20} generally recommends methods that allow deviations from the anticipated rule, as splitting and widening do. We have not yet quantified the consequences for the selective sequence of a decision that deviates from the rule. Second, the outcomes must follow a known parametric model or be symmetric about the effect. The description of the confidence set and all numerical results apart from one design with binary responses are for the normal model with known variance, which is the standard approximation for accumulating estimates of a treatment effect. With an unknown variance the guarantee holds for the standardized effect under rules based on $t$-statistics (Proposition~\ref{prop:variance}), and with a wrong model the procedure loses its guarantee, although in an example with Student $t$ outcomes the proportion of misses remained below $\alpha$ (Supplementary Material, Table~S9). Third, we ignore delayed outcomes, and fourth, we assume the subgroups to be independent, which excludes shared control arms and borrowing. Finally, unless the subgroup passed by a clear margin, the set reported at the moment of selection is unbounded below or very long, and the first analysis should therefore be planned some observations after the interim analysis.

In the Supplementary Material, we give one-sided versions of the sequence and a hybrid of the selective and the widened set, each at level $\alpha/2$, which requires no choice at the design stage and controls the false coverage rate, but not the coverage given the decision (Section~S8 and Proposition~S1).

Several questions remain open. We do not know whether the confidence set is an interval for mixing laws other than the normal, or which mixing law is efficient given selection, beyond the order of the term in Theorem~\ref{thm:mixture}. Outside the normal model, the price of not knowing the alternative and the shape of the set of a centered mixing law are open, we have no general condition for a concave $\psi$, and our one numerical example has binary responses and a mild rule. With selection at several looks, we do not know whether the set is an interval during the first $1/\rho$ observations after the last look, and we have not described the set at that look. We have not established the validity of choosing between conditioning and widening at the interim analysis. For procedures that are valid given the decision alone whatever the other effects, we have bounded the improvement on Theorem~\ref{thm:lower} only for those that use the other subgroups through their interim data. The comparison with confirmatory adaptive designs other than the one of Section~\ref{sec:numerical-stopping}, such as those based on conditional error functions \citep{brannath2026anytime}, with group sequential designs with several analyses and with sample size reassessment remains open, and so do, under an unknown variance, the expected stopping times and a sequence for the mean that is as efficient as the one for the standardized effect. A version for estimators that are only asymptotically normal would have an asymptotic guarantee, which we expect to be least accurate when selection is a rare event. The most important extension for practice is to dependent subgroups and to estimators that adjust for covariates, for which the conditional law of the interim data involves nuisance parameters.

\section*{Supplementary material}
\label{SM}
The Supplementary Material includes the proofs of all results, the results for Student $t$ outcomes and symmetric outcomes, two extensions, the numerical methods, an illustration with a simulated trial and additional numerical results.

\bibliographystyle{plainnat}
\bibliography{references}

\end{document}

%% file: macros.tex
\let\Pr\relax
\DeclareMathOperator{\Pr}{pr}
\newcommand{\var}{\mathrm{var}}
\newcommand{\kl}{\textnormal{\scshape kl}}
\newcommand{\dd}{\mathrm{d}}
\newcommand{\none}{n_1}
\newcommand{\Sel}{\mathcal{S}}                  %
\newcommand{\Dec}{\mathcal{D}}                  %
\newcommand{\Lsel}{\Lambda^{\mathrm{s}}}        %
\newcommand{\Msel}{M^{\mathrm{s}}}              %
\newcommand{\Msp}{M^{\mathrm{sp}}}              %
\newcommand{\Cun}{C^{\mathrm{u}}}               %
\newcommand{\Cw}{C^{\mathrm{w}}}                %
\newcommand{\Csp}{C^{\mathrm{sp}}}              %
\newcommand{\thetahat}{\hat\theta}
\newcommand{\taus}{\tau^{\mathrm{s}}}
\newcommand{\tauw}{\tau^{\mathrm{w}}}
\newcommand{\tausp}{\tau^{\mathrm{sp}}}
\newcommand{\taum}{\tau^{\mathrm{m}}}              %
\newcommand{\Os}{O^{\mathrm{s}}}
\newcommand{\Ow}{O^{\mathrm{w}}}
\newcommand{\Osp}{O^{\mathrm{sp}}}
\newcommand{\bs}{b_{\mathrm{s}}}
\newcommand{\bw}{b_{\mathrm{w}}}
\newcommand{\Linv}{\Lambda^{\mathrm{inv}}}       %
\newcommand{\KLone}{\mathcal{K}}                %

%% file: statements.tex
\newcommand{\stmtAssumption}{%
The data streams of the $K$ subgroups are independent.}

\newcommand{\stmtAssumptionIntervals}{%
In the normal model, for every subgroup $k$, every value $s$ of the decision in which $k$ is selected and every value $w$ of $W_k$, the set of values of $(\thetahat_{km_1}, \ldots, \thetahat_{km_J})$ for which the decision is $s$ is a product of intervals with end-points $L_{ksj}(w) \le U_{ksj}(w)$ $(j = 1, \ldots, J)$, possibly infinite, that are measurable functions of $w$.}

\newcommand{\stmtValidity}{%
Let Assumption~\ref{ass:independent} hold and let the mixing laws not depend on the data. Let $k$ be a subgroup and $s$ a value of the decision in which $k$ is selected, with $\Pr\{\Dec = s\} > 0$. Then, for every $\alpha \in (0,1)$ and every value of $\theta_k$ in $\Theta$,
\[
 \Pr\{\theta_k \in C_{kt} \ (t = \none, \none + 1, \ldots) \mid \Dec = s, W_k\} \ge 1 - \alpha
\]
almost surely on the event $\Dec = s$. Consequently $\Pr\{\theta_k \in C_{kT} \mid \Dec = s\} \ge 1 - \alpha$ for every random time $T \ge \none$, whatever its dependence on the data.}

\newcommand{\stmtFCR}{%
Under the conditions of Proposition~\ref{prop:validity}, assume that for each selected subgroup $k$ the set $C_{kT_k}$ is reported at a random time $T_k \ge \none$. Then
\[
 E\left[ \frac{\#\{k \in \Sel : \theta_k \notin C_{kT_k}\}}{\max(R, 1)} \right] \le \alpha\, \Pr\{R \ge 1\} \le \alpha .
\]}

\newcommand{\stmtGain}{%
Let $A$ be a selection event, let $\theta_0 \ne \theta_1$ be values in $\Theta$ for which $\KLone$ is positive and finite, and let $t \ge \none$. In the normal model, $\delta = \theta_1 - \theta_0$ and $\KLone = \delta^2/2$.

(i) Under $\theta_1$ and given $A$, the expected logarithm of the selective likelihood ratio is
\[
 E_{\theta_1}\{\log \Lsel_t(\theta_1; \theta_0) \mid A\} = G + (t - \none)\KLone ,
\]
where $G = E_{\theta_1}\{\log \Lsel_{\none}(\theta_1; \theta_0) \mid A\}$ is the Kullback--Leibler divergence of the conditional law of the interim data given $A$ under $\theta_0$ from that under $\theta_1$. In the normal model,
\[
 G = \none\delta^2/2 - \{\psi(\theta_1) - \psi(\theta_0) - \delta\psi'(\theta_1)\} ,
\]
and $G = E_{\theta_1}[\log\{g_{\theta_1}(\bar X)/g_{\theta_0}(\bar X)\} \mid A]$ is also the divergence of the conditional law of $\bar X$ given $A$ under $\theta_0$ from that under $\theta_1$, where $g_\theta$ is the density of $\bar X$ given $A$ under $\theta$.

(ii) The gain satisfies $0 \le G < \infty$. In the normal model $G > 0$, and if $\psi$ is concave, then $G \le \none\delta^2/2$, with equality only if $p$ is constant.

(iii) If $V \ge 0$ is a function of $X_1, \ldots, X_t$ with $E_{\theta_0}(V \mid A) \le 1$, then $E_{\theta_1}(\log V \mid A) \le G + (t - \none)\KLone$. The split likelihood ratio $\Lambda_t(\theta_1; \theta_0)/\Lambda_{\none}(\theta_1; \theta_0)$ is such a function, and its expected logarithm is $(t - \none)\KLone$.

(iv) In the normal model, as $\delta \to 0$ with $\theta_1$ fixed, $G = (\delta^2/2)\,\var_{\theta_1}(S_{\none} \mid A) + O(\delta^3)$.

(v) For the decision of a design as in Section~\ref{sec:setting} and given $W_k$, let $m$ be the number of observations that the subgroup has yielded when the selection ends, that is, $m = m_j$ when $j$ is the last selection look at which it is observed, and let $q_i(d) = \Pr_{\theta_i}\{\Dec = d\}$ for $i = 0, 1$ and the values $d$ of the decision. Then $q_0(d) > 0$ whenever $q_1(d) > 0$, and
\[
 \KLone\,E_{\theta_1}(m) = \sum_d q_1(d)\log\{q_1(d)/q_0(d)\} + \sum_d q_1(d)\,G_d ,
\]
where the sums are over the values with $q_1(d) > 0$, the first sum is the Kullback--Leibler divergence of the law of the decision under $\theta_0$ from that under $\theta_1$, and $G_d \ge 0$ is the divergence of the conditional law of the observed data of the subgroup given $\Dec = d$ under $\theta_0$ from that under $\theta_1$. If the subgroup is selected under $d$, then $G_d$ is the gain of (i) for $A = \{\Dec = d\}$.}

\newcommand{\stmtRepresentation}{%
Let $t \ge \none$.

(i) For a fixed alternative, $\Lsel_t(\theta_1; \theta_0) \ge 1/\alpha$ if and only if $\Lambda_t(\theta_1; \theta_0) \ge \alpha^{-1} p(\theta_1)/p(\theta_0)$.

(ii) For any mixing laws and any $\theta_0$ with $M_t(\theta_0) < \infty$, let $\Pi_t(\dd\theta) = \Lambda_t(\theta; \theta_0)\,\nu_{\theta_0}(\dd\theta)/M_t(\theta_0)$. Then
\[
 \Msel_t(\theta_0) = M_t(\theta_0)\, p(\theta_0) \int \frac{\Pi_t(\dd\theta)}{p(\theta)} .
\]

(iii) In the normal model, let the mixing law be centered with $\nu$ normal with mean zero and variance $\rho$. Then $\Pi_t$ is normal with mean $\mu_t = \theta_0 + \kappa_t(\thetahat_t - \theta_0)$ and variance $v_t$, where $\kappa_t = t\rho/(1 + t\rho)$ and $v_t = \rho/(1 + t\rho)$. If moreover $\psi$ is concave, then
\[
 \exp\{\psi'(\mu_t)^2 v_t/2\} \le \frac{\Msel_t(\theta_0)}{M_t(\theta_0)}\, \frac{p(\mu_t)}{p(\theta_0)} \le (1 - \none v_t)^{-1/2} \exp\left\{ \frac{\psi'(\mu_t)^2 v_t}{2(1 - \none v_t)} \right\} .
\]}

\newcommand{\stmtCompare}{%
Fix $\alpha \in (0, 1)$, a selection event $A$ and values $\theta_0 \ne \theta_1$ in $\Theta$ for which $\KLone$ is positive and finite. For a level $b$ let $\tau(b) = \inf\{t \ge \none : \log \Lambda_t(\theta_1; \theta_0) \ge b\}$. The selective and the widened test of $\theta_0$ against $\theta_1$ stop at $\taus = \tau(\bs)$ and $\tauw = \tau(\bw)$, where $\bs = \log(1/\alpha) + \log\{p(\theta_1)/p(\theta_0)\}$ and $\bw = \log(1/\alpha) + \log(K/R)$, and the split test stops at $\tausp = \inf\{t \ge \none : \log\{\Lambda_t(\theta_1; \theta_0)/\Lambda_{\none}(\theta_1; \theta_0)\} \ge \log(1/\alpha)\}$.

(i) If $p(\theta_1)/p(\theta_0) \le K/R$, then $\taus \le \tauw$ for every data sequence; if $p(\theta_1)/p(\theta_0) \ge K/R$, then $\taus \ge \tauw$.

(ii) Under $\theta_1$ and given $A$, the three stopping times have finite expectations, and
\begin{align*}
 E_{\theta_1}(\taus - \none \mid A) &= (1/\KLone)\,\{\log(1/\alpha) - G + E_{\theta_1}(\Os \mid A)\}, \\
 E_{\theta_1}(\tauw - \none \mid A) &= (1/\KLone)\,[\log(1/\alpha) + \log(K/R) - \log\{p(\theta_1)/p(\theta_0)\} - G + E_{\theta_1}(\Ow \mid A)], \\
 E_{\theta_1}(\tausp - \none \mid A) &= (1/\KLone)\,\{\log(1/\alpha) + E_{\theta_1}(\Osp)\},
\end{align*}
where $\Os$, $\Ow$ and $\Osp$ are the nonnegative excesses of the three logarithmic likelihood ratios over their levels at the stopping times.

(iii) Let $c_\xi = E_{\theta_1}\{(\xi^+)^2\}/\KLone$, which may be infinite, where $\xi = \log\{f_{\theta_1}(X_1)/f_{\theta_0}(X_1)\}$. Then $E_{\theta_1}(\Osp) \le c_\xi$ and, for $b = \bs$ and $b = \bw$,
\[
 E_{\theta_1}(O \mid A) \le c_\xi + E_{\theta_1}[\{\log \Lambda_{\none}(\theta_1; \theta_0) - b\}^+ \mid A] .
\]
If $\xi \le c^*$ almost surely for a constant $c^*$, both bounds hold with $c^*$ in place of $c_\xi$. In the normal model $c_\xi \le 2 + \delta^2/2$.}

\newcommand{\stmtThresholdShort}{%
In the setting of Theorem~\ref{thm:compare}, let $H > 0$ be a function of the first $\none$ observations of the subgroup and let $\tau_H = \inf\{t \ge \none : \Lambda_t(\theta_1; \theta_0) \ge H/\alpha\}$, so that $H = 1$, $H = K/R$, $H = p(\theta_1)/p(\theta_0)$ and $H = \Lambda_{\none}(\theta_1; \theta_0)$ give the unadjusted, the widened, the selective and the split test.

(i) For every bounded stopping time $T \ge \none$ with respect to $(\mathcal{F}_t)$, $E_{\theta_0}\{\Lambda_T(\theta_1; \theta_0)/H \mid A\} = \{p(\theta_1)/p(\theta_0)\}\,E_{\theta_1}(1/H \mid A)$. We call $H$ a valid factor if this mean is at most one, which for a constant $H$ is the case if and only if $H \ge p(\theta_1)/p(\theta_0)$. For a valid factor, $\Pr_{\theta_0}\{\tau_H < \infty \mid A\} \le \alpha$, and $E_{\theta_1}(\log H \mid A) \ge \log\{p(\theta_1)/p(\theta_0)\}$ with equality only if $H = p(\theta_1)/p(\theta_0)$ almost surely on $A$.

(ii) For every real $b$, $\Pr_{\theta_0}\{\tau(b) < \infty \mid A\} = e^{-b}\,\{p(\theta_1)/p(\theta_0)\}\,E_{\theta_1}[\exp\{-O(b)\} \mid A]$, where $O(b) \ge 0$ is the excess of $\log \Lambda_t(\theta_1; \theta_0)$ over $b$ at $\tau(b)$. Every level $b$ at which this probability is at most $\alpha$ thereby satisfies $b \ge \bs - E_{\theta_1}\{O(b) \mid A\}$, and $\bs$ is such a level. If the distribution of $\xi$ has no atoms, there is a smallest such level $b^*_\alpha$. If moreover $\xi$ has a finite second moment under $\theta_0$ and under $\theta_1$, then $b^*_\alpha - \bs \to \log \gamma$ as $\alpha \to 0$, where $\gamma \in (0, 1)$ depends on the laws of $\xi$ under the two hypotheses only.}

\newcommand{\stmtLower}{%
Let $A$ be a selection event, let $\theta_0 \ne \theta_1$ be values in $\Theta$ for which $\KLone$ is positive and finite, and let $\alpha \in (0, 1)$ and $\beta \in [0, 1 - \alpha)$. Let $\tau \ge \none$ be a stopping time with respect to $(\mathcal{F}_t)$ with $E_{\theta_1}(\tau \mid A) < \infty$, and let $\chi \in \{0, 1\}$ be an $\mathcal{F}_\tau$-measurable test with $\Pr_{\theta_0}\{\chi = 1 \mid A\} \le \alpha$ and $\Pr_{\theta_1}\{\chi = 1 \mid A\} \ge 1 - \beta$. Then
\[
 E_{\theta_1}(\tau - \none \mid A) \ge (1/\KLone)\,\{\kl(1 - \beta, \alpha) - G\}^+ ,
\]
where $\kl(x, y) = x\log(x/y) + (1 - x)\log\{(1 - x)/(1 - y)\}$ and $G$ is the gain of Theorem~\ref{thm:gain}. The selective test of Theorem~\ref{thm:compare}, which rejects at $\taus$, satisfies $\Pr_{\theta_0}\{\taus < \infty \mid A\} \le \alpha$ and $\Pr_{\theta_1}\{\taus < \infty \mid A\} = 1$, and its expected stopping time exceeds the bound for $\beta = 0$, in which $\kl(1, \alpha) = \log(1/\alpha)$, by at most $E_{\theta_1}(\Os \mid A)/\KLone$.}

\newcommand{\stmtCondModel}{%
In an exponential family, let $A$ be a selection event and $t \ge \none$.

(i) The laws of $X_1, \ldots, X_t$ given $A$ under $\theta \in \Theta$ form an exponential family with natural parameter $\theta$, sufficient statistic $S_t$ and cumulant function $t\omega + \psi$. The function $\psi$ is infinitely differentiable on $\Theta$, and
\begin{align*}
 E_\theta(S_t \mid A) &= t\omega'(\theta) + \psi'(\theta), \\
 \var_\theta(S_t \mid A) &= t\omega''(\theta) + \psi''(\theta) = \var_\theta(S_{\none} \mid A) + (t - \none)\omega''(\theta) .
\end{align*}
In particular $\psi'' \ge -\none\omega''$.

(ii) For $\theta_0 \ne \theta_1$ in $\Theta$ and $\delta = \theta_1 - \theta_0$, the gain of Theorem~\ref{thm:gain} is
\[
 G = \none\KLone + \delta\psi'(\theta_1) - \{\psi(\theta_1) - \psi(\theta_0)\} = \delta^2 \int_0^1 (1 - x)\,\var_{\theta_1 - x\delta}(S_{\none} \mid A)\,\dd x ,
\]
and it is also the Kullback--Leibler divergence of the conditional law of $S_{\none}$ given $A$ under $\theta_0$ from that under $\theta_1$. Thus $G \le \none\KLone$ if $\psi$ is concave between $\theta_0$ and $\theta_1$, and as $\delta \to 0$ with $\theta_1$ fixed, $G = (\delta^2/2)\,\var_{\theta_1}(S_{\none} \mid A) + O(\delta^3)$.

(iii) If $\theta_0$ and $\theta_0 + \delta$ belong to $\Theta$ and $\delta > 0$, then $\Lsel_t(\theta_0 + \delta; \theta_0)$ is nonincreasing in $\theta_0$, and strictly decreasing if $t > \none$. For $\delta < 0$ it is nondecreasing, and strictly increasing if $t > \none$.}

\newcommand{\stmtShape}{%
In the normal model with a centered mixing law $\nu$, let $A$ be an event with $p > 0$ that is determined by the first $\none$ observations and let $t \ge \none$.

(i) For every $\delta > 0$ the function $\theta_0 \mapsto \Lsel_t(\theta_0 + \delta; \theta_0)$ is strictly decreasing, and for every $\delta < 0$ it is strictly increasing.

(ii) Let $M^+_t(\theta_0)$ and $M^-_t(\theta_0)$ be the integrals of $\Lsel_t(\theta_0 + \delta; \theta_0)$ with respect to $\nu$ over $\delta > 0$ and over $\delta < 0$. Then $M^+_t$ is nonincreasing, $M^-_t$ is nondecreasing, and $C_t$ is contained in the interval $\{\theta_0 : M^+_t(\theta_0) < 1/\alpha, \ M^-_t(\theta_0) < 1/\alpha\}$. This interval is bounded if $t > \none$ and $\nu$ gives positive mass to $(0, \infty)$ and to $(-\infty, 0)$. The convex hull of $C_t$ has the coverage stated in Proposition~\ref{prop:validity}.

(iii) Let $\nu$ be normal with mean zero and variance $\rho$. If $t \ge \none + 1/\rho$, then $\log \Msel_t$ is strictly convex and $C_t$ is an open interval. If $A = \{L < \bar X < U\}$ with $-\infty \le L < U \le \infty$, then for every $t \ge \none$ the function $\log \Msel_t$ has a positive second derivative at each of its stationary points. It thereby has at most one such point, and $C_t$ is an open interval.

(iv) If $\psi$ is concave, $p$ is nondecreasing and $\nu$ is symmetric about zero, then $\Msel_t(\theta_0) \ge M_t(\theta_0)$ for all $\theta_0 \ge \thetahat_t$, and thus $\sup C_t \le \sup \Cun_t$.}

\newcommand{\stmtBounded}{%
In the normal model with a centered mixing law $\nu$, let $A = \{\bar X > L\}$ with $L$ finite. Let $z = \none^{1/2}(\bar X - L)$, which is positive on $A$, $u_0 = \none^{1/2}(L - \theta_0)$ and $\zeta(x) = \Phi(-x)/\phi(x)$, and let $m_\nu(x) = \int \exp(x\delta)\,\nu(\dd\delta)$, finite or infinite, be the moment generating function of the mixing law.

(i) At the interim, $\Lsel_{\none}(\theta_0 + \delta; \theta_0) = \exp(\none^{1/2}\delta z)\, \zeta(u_0)/\zeta(u_0 - \none^{1/2}\delta)$, and for every mixing law $\Msel_{\none}(\theta_0) \to m_\nu(\none^{1/2}z)$ as $\theta_0 \to -\infty$. Thus $C_{\none}$ is unbounded below if $m_\nu(\none^{1/2}z) < 1/\alpha$ and bounded below if $m_\nu(\none^{1/2}z) > 1/\alpha$. If $\nu$ is normal with mean zero and variance $\rho$, then $m_\nu(x) = \exp(\rho x^2/2)$, and the two cases are $z < z^*$ and $z > z^*$ with $z^* = \{2\log(1/\alpha)/(\none\rho)\}^{1/2}$. If $m_\nu(x)$ is infinite for every $x > 0$, as for a Cauchy or a Student $t$ mixing law, then $C_{\none}$ is bounded below.

(ii) For the normal mixing law and with $\eta = \none^{1/2}(\theta - L)$, $\Pr_\theta\{z < z^* \mid A\} = \{\Phi(z^* - \eta) - \Phi(-\eta)\}/\Phi(\eta)$.

(iii) Assume that $\nu$ gives positive mass to $(0, \infty)$ and to $(-\infty, 0)$. For every $t > \none$, $\Msel_t(\theta_0) \to \infty$ as $\theta_0 \to -\infty$, and for every $t \ge \none$, $\Msel_t(\theta_0) \to \infty$ as $\theta_0 \to \infty$. Thus $C_t$ is bounded for $t > \none$ and bounded above for $t = \none$. Moreover, for $t > \none$,
\begin{align*}
 \log \Lsel_t(\theta_0 + \delta; \theta_0) = {} & \log \{\Lambda_t(\theta_0 + \delta; \theta_0)/\Lambda_{\none}(\theta_0 + \delta; \theta_0)\} \\
 & + \none^{1/2}\delta z + \log \{\zeta(u_0)/\zeta(u_0 - \none^{1/2}\delta)\},
\end{align*}
and the last term tends to zero as $\theta_0 \to -\infty$.}

\newcommand{\stmtWidth}{%
In the normal model, let $A$ be an event with $p > 0$ that is determined by the first $\none$ observations and for which $\psi$ is concave, let the mixing law be centered with $\nu$ normal with mean zero and variance $\rho$, and let
\[
 w_t = \left\{ \frac{2\log(1/\alpha) + \log(1 + t\rho)}{t\kappa_t} \right\}^{1/2}, \qquad \kappa_t = \frac{t\rho}{1 + t\rho},
\]
be the half-width of the unadjusted sequence $\Cun_t$. Along every data sequence for which $\thetahat_t$ converges to a finite limit $\theta_\infty$, as $t \to \infty$,
\begin{align*}
 \sup C_t &= \thetahat_t - \psi'(\thetahat_t)/t + w_t\{1 - \psi''(\thetahat_t)/(2t)\} + o(w_t/t), \\
 \inf C_t &= \thetahat_t - \psi'(\thetahat_t)/t - w_t\{1 - \psi''(\thetahat_t)/(2t)\} + o(w_t/t) .
\end{align*}
Consequently the half-width $w^{\mathrm{s}}_t = (\sup C_t - \inf C_t)/2$ satisfies $t\{(w^{\mathrm{s}}_t)^2 - w_t^2\}/w_t^2 \to -\psi''(\theta_\infty)$, a limit in $[0, \none)$. The corresponding limit is $\none$ for the split sequence, whose half-width is $w_{t - \none}$, and it is infinite for the widened sequence when $R < K$, since its half-width $w^{\mathrm{w}}_t$ satisfies $t\{(w^{\mathrm{w}}_t)^2 - w_t^2\} \to 2\log(K/R)$. The mid-point of $C_t$ differs by $o(w_t/t)$ from the conditional maximum likelihood estimate, the solution $\tilde\theta_t$ of $t\theta + \psi'(\theta) = S_t$.}

\newcommand{\stmtBall}{%
Under the conditions of Theorem~\ref{thm:width}, let $\tilde\theta_t$ be the conditional maximum likelihood estimate, let $i_t(\theta) = t + \psi''(\theta)$, which is the Fisher information about $\theta$ in the first $t$ observations given $A$, and let $r_t = t^{1/2}w_t$. Then, as $t \to \infty$,
\[
 \sup C_t = \tilde\theta_t + r_t\,i_t(\tilde\theta_t)^{-1/2} + o(w_t/t), \qquad \inf C_t = \tilde\theta_t - r_t\,i_t(\tilde\theta_t)^{-1/2} + o(w_t/t) .
\]}

\newcommand{\stmtVariance}{%
Let the observations of each subgroup be independent with the $N(\mu, \sigma^2)$ distribution, where $\mu$ and $\sigma > 0$ are unknown and may differ between the subgroups, let the data streams of the subgroups be independent, and let $\theta = \mu/\sigma$ be the standardized effect of the subgroup under consideration. Let $Q_t = X_1^2 + \cdots + X_t^2$ and $R_t = S_t/Q_t^{1/2}$, and for real $a$ let $h_t(a) = \int_0^\infty u^{t-1}\exp(-u^2/2 + au)\,\dd u$ and
\[
 \Linv_t(\theta; \theta_0) = \exp\{-t(\theta^2 - \theta_0^2)/2\}\,h_t(\theta R_t)/h_t(\theta_0 R_t) .
\]
Let $A$ be the event that the decision is the realized one, and assume that, when the interim data of the other subgroups are given, $A$ is determined by the first $\none$ observations of the subgroup and does not change when these observations are multiplied by a positive constant.

(i) The probability of $A$ depends on $\mu$ and $\sigma$ through $\theta$ only. With this probability $p(\theta)$, with $\Linv_t$ in place of $\Lambda_t$ in Definition~\ref{def:selective-eprocess} and with $W_k$ the interim data of the other subgroups, Proposition~\ref{prop:validity} and Corollary~\ref{cor:fcr} hold for the standardized effects $\theta_k = \mu_k/\sigma_k$, whatever the values of the $\sigma_k$.

(ii) Let $\none \ge 2$ and let $T = \none^{1/2}\bar X/s$ be the interim $t$-statistic of the subgroup, where $s^2$ is the sample variance of its first $\none$ observations. If $A = \{L < T < U\}$ with $-\infty \le L < U \le \infty$, then $p(\theta)$ is the probability that a variable with the noncentral $t$ distribution with $\none - 1$ degrees of freedom and noncentrality $\none^{1/2}\theta$ lies between $L$ and $U$.}

\newcommand{\stmtMixture}{%
In the normal model, let $A$ be an event with $p > 0$ that is determined by the first $\none$ observations, let $\theta_0$ be fixed, and for $\theta \ne \theta_0$ let $G(\theta)$ denote the gain of Theorem~\ref{thm:gain} for $\theta$ against $\theta_0$.

(i) Let the mixing law be centered with $\nu$ normal with mean zero and variance $\rho$, let $\theta_1 \ne \theta_0$ and $\delta = \theta_1 - \theta_0$, and let $\taum_\alpha = \inf\{t \ge \none : \Msel_t(\theta_0) \ge 1/\alpha\}$ be the time at which the selective confidence sequence of level $\alpha$ first excludes $\theta_0$. Then, whenever $\log(1/\alpha) \ge 1$,
\[
 E_{\theta_1}(\taum_\alpha - \none \mid A) \le (2/\delta^2)\,[\log(1/\alpha) - G(\theta_1) + \log\{1 + 2\rho\log(1/\alpha)/\delta^2\}/2 + C_1 + r_\alpha] ,
\]
where $C_1 = -\psi(\theta_1) + \delta^2/(2\rho) + \lambda(\delta)$ with $\lambda(\delta) = 2(1 + \delta^2/4)\Phi(|\delta|/2) + |\delta|\phi(\delta/2)$, and where $r_\alpha$ is bounded in $\alpha$ and tends to zero as $\alpha \to 0$.

(ii) Let $\tau \ge \none$ be a stopping time with respect to $(\mathcal{F}_t)$ with $\Pr_{\theta_0}\{\tau < \infty \mid A\} \le \alpha$ and $\Pr_\theta\{\tau < \infty \mid A\} = 1$ for every $\theta \ne \theta_0$, and let
\[
 \Delta_\tau(\theta) = \{(\theta - \theta_0)^2/2\}\,E_\theta(\tau - \none \mid A) - \{\log(1/\alpha) - G(\theta)\}
\]
for $\theta \ne \theta_0$, which is nonnegative by Theorem~\ref{thm:lower}. Let $w$ be a normal law with variance $\rho_w$, and let $E_w$ denote the expectation when $\theta$ is drawn from $w$ and the observations then follow $\Pr_\theta\{\cdot \mid A\}$. Then
\[
 \int \Delta_\tau(\theta)\,w(\dd\theta) \ge E_w[\log\{1 + \rho_w(\tau - \none)\}]/2 .
\]
Whenever $\log(1/\alpha) \ge 1$, the right-hand side is at least $\log\log(1/\alpha)/2 - C_w$ for a constant $C_w$ that depends on neither $\alpha$ nor $\tau$, and for the stopping time $\taum_\alpha$ of (i) the left-hand side is at most $\log\log(1/\alpha)/2 + C'_w$ for a constant $C'_w$ that does not depend on $\alpha$.}

%% file: generated/num_numbers.tex
\newcommand{\numPzero}{0.159}
\newcommand{\numPone}{0.869}
\newcommand{\numSelRatio}{5.48}

\newcommand{\numGain}{1.07}
\newcommand{\numGainMax}{2.25}
\newcommand{\numGainShare}{48}
\newcommand{\numSavedSplit}{23.8}
\newcommand{\numPerUnit}{22.2}
\newcommand{\numZstar}{1.09}

\newcommand{\numUnbThrTrue}{41}
\newcommand{\numUnbThrNull}{89}

\newcommand{\numInfoLoss}{16.7}

\newcommand{\numBoundEighty}{18.6}

%% file: generated/num_decision.tex
\newcommand{\numMaxFCR}{2.1}
\newcommand{\numSplitGainMin}{6}
\newcommand{\numSplitGainMax}{60}
\newcommand{\numSplitRelMin}{5}
\newcommand{\numSplitRelMax}{30}
\newcommand{\numCondFaster}{4}
\newcommand{\numCondSlower}{7}
\newcommand{\numCondTied}{3}

\newcommand{\numDirectionOf}{10}
\newcommand{\numDiffSeMin}{0.2}
\newcommand{\numDiffSeMax}{0.6}
\newcommand{\numCloseMax}{4}

\newcommand{\numMinDeclared}{99.9}

%% file: generated/num_decision_only.tex
\newcommand{\numDecOnlyResidualObs}{0.0001}

\newcommand{\numDecOnlyRevResidualObs}{4.6}

%% file: generated/num_coverage.tex
\newcommand{\numCovWorstValid}{2.8}
\newcommand{\numCovUnadjStrict}{36}
\newcommand{\numCovFiveStrict}{8}

%% file: generated/num_stopping.tex
\newcommand{\numBound}{42.8}
\newcommand{\numSelStop}{49.7}

\newcommand{\numExcessObs}{6.9}

\newcommand{\numSplitMinusSel}{21.0}
\newcommand{\numWidenTwoStop}{31.3}

%% file: generated/num_threshold.tex
\newcommand{\numThrLevelSel}{3.9}
\newcommand{\numThrLevelUnadj}{17.6}
\newcommand{\numThrLevelWidenTwo}{9.8}

\newcommand{\numThrFactor}{4.23}

\newcommand{\numThrStop}{44.8}

\newcommand{\numThrJensenObs}{1.9}

%% file: generated/num_mixture.tex
\newcommand{\numMixStop}{77.4}
\newcommand{\numMixRatio}{1.81}
\newcommand{\numMixRatioTwelve}{1.09}

\newcommand{\numMixRemMin}{5}
\newcommand{\numMixRemMax}{12}
\newcommand{\numMixRemEvMin}{0.2}
\newcommand{\numMixRemEvMax}{0.5}
\newcommand{\numMixConst}{1.85}

%% file: generated/num_average.tex
\newcommand{\numAvgDiffFive}{0.55}

\newcommand{\numAvgShareFive}{74}

\newcommand{\numAvgDiffOne}{0.44}

\newcommand{\numAvgShareOne}{80}

%% file: generated/num_sensitivity.tex
\newcommand{\numSensRows}{32}

\newcommand{\numSensSplitMin}{9.3}
\newcommand{\numSensSplitMax}{37.6}

\newcommand{\numSensFaster}{10}
\newcommand{\numSensSlower}{20}

\newcommand{\numSensWidenSlowest}{37.6}

%% file: generated/num_example.tex
\newcommand{\numExTrialTotal}{300}

\newcommand{\numExTrialWorstEverUnadj}{1.10}

\newcommand{\numExTrialWorstEverWiden}{1.10}

\newcommand{\numExTrialWidthBothWiden}{0.35}

\newcommand{\numExTrialWorstEverSplit}{1.01}

\newcommand{\numExTrialWidthBothSplit}{0.64}

\newcommand{\numExTrialWorstEverCond}{1.22}

\newcommand{\numExTrialWidthBothCond}{0.47}

%% file: generated/num_strict.tex
\newcommand{\numStrictGroups}{4}

\newcommand{\numStrictTotal}{300}

\newcommand{\numStrictMissSEMax}{0.10}

\newcommand{\numStrictWorstEverUnadj}{4.89}

\newcommand{\numStrictNullWidthWiden}{0.41}

\newcommand{\numStrictWorstEverWiden}{1.13}

\newcommand{\numStrictNullWidthSplit}{0.43}

\newcommand{\numStrictNullWidthCond}{0.40}

\newcommand{\numStrictWorstEverCond}{1.15}

%% file: generated/num_coverage_short.tex
\newcommand{\numCovShortLater}{50}

\newcommand{\numCovShortUnadjMid}{9.2}
\newcommand{\numCovShortTwoMid}{4.5}
\newcommand{\numCovShortFiveMid}{1.7}

\newcommand{\numCovShortUnadjStrict}{32.7}
\newcommand{\numCovShortTwoStrict}{17.2}
\newcommand{\numCovShortFiveStrict}{6.9}

%% file: generated/num_significant.tex
\newcommand{\numSigCutZ}{1.96}

\newcommand{\numSigLevel}{2.5}

\newcommand{\numSigNullOneProb}{4.87}

\newcommand{\numSigNullOneEverUnadj}{16.56}
\newcommand{\numSigNullOneFinalUnadj}{3.30}

\newcommand{\numSigFcrMaxUnadj}{0.89}

\newcommand{\numSigNullOneEverWiden}{8.07}
\newcommand{\numSigNullOneFinalWiden}{1.58}

\newcommand{\numSigRightZeroWiden}{75}

\newcommand{\numSigFcrMaxWiden}{0.44}

\newcommand{\numSigNullOneEverSplit}{1.01}

\newcommand{\numSigRightZeroSplit}{29}

\newcommand{\numSigNullOneEverCond}{0.98}

\newcommand{\numSigRightZeroCond}{42}

\newcommand{\numSigWorstEverCond}{1.15}

%% file: generated/num_fixed.tex
\newcommand{\numFixTotalOneEighty}{70}

\newcommand{\numFixNullGivenOneEighty}{15.0}

\newcommand{\numFixByOneEightyCond}{21}

\newcommand{\numFixTotalOneNinety}{96}

\newcommand{\numFixNullGivenOneNinety}{13.0}

\newcommand{\numFixByOneNinetyCond}{38}

\newcommand{\numFixTotalTwoEighty}{90}

\newcommand{\numFixNullGivenTwoEighty}{7.3}

\newcommand{\numFixTotalTwoNinety}{117}

\newcommand{\numFixNullGivenTwoNinety}{6.9}

\newcommand{\numFixMeanOneUnadj}{94}
\newcommand{\numFixEightyPointOneUnadj}{128}
\newcommand{\numFixNinetyPointOneUnadj}{164}

\newcommand{\numFixMeanOneSplit}{148}

\newcommand{\numFixMeanOneCond}{127}
\newcommand{\numFixEightyPointOneCond}{176}
\newcommand{\numFixNinetyPointOneCond}{217}

\newcommand{\numFixCondTotalOneEighty}{117}

\newcommand{\numFixPriceDecisionOneEighty}{47}
\newcommand{\numFixPriceTimeOneEighty}{59}
\newcommand{\numFixPriceBothOneEighty}{106}

\newcommand{\numFixCondTotalOneNinety}{147}

%% file: generated/num_binary.tex
\newcommand{\numBinGroups}{5}
\newcommand{\numBinNull}{0.2}
\newcommand{\numBinAlt}{0.4}
\newcommand{\numBinInterim}{13}
\newcommand{\numBinNeeded}{4}

\newcommand{\numBinLong}{300}

\newcommand{\numBinSelectNull}{25.3}
\newcommand{\numBinSelectAlt}{83.1}

\newcommand{\numBinEvidence}{1.36}
\newcommand{\numBinDecision}{0.74}
\newcommand{\numBinGain}{0.69}

\newcommand{\numBinBound}{22.0}
\newcommand{\numBinTestCond}{25.2}
\newcommand{\numBinTestSplit}{31.3}

\newcommand{\numBinTestWiden}{23.5}

\newcommand{\numBinDesignLevel}{4.96}

\newcommand{\numBinDesignLevelGiven}{19.6}

\newcommand{\numBinMissLongUnadj}{4.1}

\newcommand{\numBinMissLongCond}{2.0}

\newcommand{\numBinWidenFailsFrom}{3}

%% file: generated/num_variance.tex
\newcommand{\numVarMissSelOne}{3.0}

\newcommand{\numVarCondObsOne}{132.7}

\newcommand{\numVarCostObsOne}{4.3}

\newcommand{\numVarCostObsStrict}{7.1}

%% file: generated/num_geometry.tex
\newcommand{\numGeoTangent}{0.52}
\newcommand{\numGeoChord}{1.70}
\newcommand{\numGeoCost}{1.18}
\newcommand{\numGeoBudgetDecision}{55}
\newcommand{\numGeoBudgetSelected}{41}
\newcommand{\numGeoBudgetRest}{4}
\newcommand{\numGeoBallEarly}{8}
\newcommand{\numGeoBallMid}{0.25}

%% file: sec_numerical.tex
\section{Numerical results}
\label{sec:numerical}

\subsection{Coverage given the decision}

Apart from the design of Section~\ref{sec:binary}, the designs of this section are in the normal model, and all have one selection look. We first illustrate the two guarantees of Remark~\ref{rem:guarantees} for a subgroup without effect that is selected when its interim $z$-statistic reaches a cut-off, with $\none = 50$, and is monitored until 600 observations (Supplementary Material, Table~S12). Given selection, the split and the selective sequence excluded the true value zero at some look with probability at most $\numCovWorstValid\%$ for each of four cut-offs, as Proposition~\ref{prop:validity} requires, whereas under the cut-off $2.326$ the unadjusted sequence did so with probability $\numCovUnadjStrict\%$ and the widened sequence, for which we set $K/R = 5$, with probability $\numCovFiveStrict\%$. The false coverage rate is controlled nevertheless, since it is an average over all trials, in which a trial without a selected subgroup counts as zero, and strict selections are rare, but the two procedures answer different questions. How much the guarantees differ depends on how strict the rule is. In a two-stage enrichment design with $\numExTrialTotal$ patients, of the size of the simplified design of \citet{li2026unbiased}, the selection is mild, and the largest probability of a miss at some look given a decision was $\numExTrialWorstEverUnadj\%$ for the unadjusted, $\numExTrialWorstEverWiden\%$ for the widened, $\numExTrialWorstEverSplit\%$ for the split and $\numExTrialWorstEverCond\%$ for the selective sequence. In such a design the conditional guarantee is not violated by the simpler procedures, and it costs precision: when both subpopulations continue without effect, the mean half-width of the final set is $\numExTrialWidthBothCond$ for conditioning, $\numExTrialWidthBothWiden$ for widening and $\numExTrialWidthBothSplit$ for splitting (Supplementary Material, Table~S17). The simpler procedures likewise do not violate the guarantee when the $\numStrictTotal$ patients belong to $\numStrictGroups$ subgroups of which only the one with the largest interim mean continues. The largest probability of a miss at some look given a decision was then $\numStrictWorstEverUnadj\%$ for the unadjusted and $\numStrictWorstEverWiden\%$ for the widened sequence, with standard errors of at most $\numStrictMissSEMax$ percentage points, for a subgroup without effect that continued although another had the effect. In this design conditioning costs no precision relative to widening when no subgroup has an effect, where the mean half-width of the final set is $\numStrictNullWidthCond$ for conditioning, $\numStrictNullWidthWiden$ for widening and $\numStrictNullWidthSplit$ for splitting, but when all four subgroups have the effect the widened set excluded zero more often than the selective set (Supplementary Material, Section~S11 and Table~S22). In a second stage of this length the unadjusted sequence fails under rules that require a significant interim result, and the widened sequence does so when the cut-off is high and $K/R$ is small. When a subgroup without effect continues only if its interim $z$-statistic is at least $2.326$ and is then monitored for $\numCovShortLater$ further observations, the unadjusted sequence excluded the true value with probability $\numCovShortUnadjStrict\%$ and the widened sequence with probability $\numCovShortTwoStrict\%$ for $K/R = 2$ and $\numCovShortFiveStrict\%$ for $K/R = 5$. Under the cut-off $1.645$ these probabilities are $\numCovShortUnadjMid\%$, $\numCovShortTwoMid\%$ and $\numCovShortFiveMid\%$, so that only the unadjusted sequence exceeds the level (Supplementary Material, Table~S23). A third design of realistic size has such a rule, and we know of no count of how often rules of this kind are used in practice. It has the patients and the stages of the first, and a subpopulation continues if and only if its interim $z$-statistic is at least $\numSigCutZ$. When neither subpopulation has an effect, one of them continues alone in $\numSigNullOneProb\%$ of the trials. When it was monitored after every observation from the interim analysis on, its effect was missed at some look with probability $\numSigNullOneEverUnadj\%$ by the unadjusted and $\numSigNullOneEverWiden\%$ by the widened sequence, against $\numSigNullOneEverSplit\%$ and $\numSigNullOneEverCond\%$ for the split and the selective sequence. At the final analysis alone the unadjusted and the widened sequence missed this effect with probability $\numSigNullOneFinalUnadj\%$ and $\numSigNullOneFinalWiden\%$, so that their failure requires looks before the final analysis. The false coverage rate over all trials was at most $\numSigFcrMaxUnadj\%$ for the unadjusted and $\numSigFcrMaxWiden\%$ for the widened sequence, since the decisions in which these sequences fail are rare and a trial in which no subpopulation continues counts as zero. The guarantee has its price here as well. When the subpopulation with the effect continued alone, the final set excluded zero with probability $\numSigRightZeroCond\%$ for conditioning, $\numSigRightZeroWiden\%$ for widening and $\numSigRightZeroSplit\%$ for splitting (Supplementary Material, Table~S24). In the three designs the split and the selective sequence do not exhaust their level. Their largest probability of a miss at some look given a decision was $\numExTrialWorstEverCond\%$ in the first, $\numStrictWorstEverCond\%$ in the second and $\numSigWorstEverCond\%$ in the third design, against the nominal $5\%$, and the variance $\rho = 0.1$ of the mixing law was not tuned to a second stage of this length, so that the widths above compare procedures that are conservative to different degrees.

\subsection{Sample size in fourteen designs}

We next consider fourteen designs with $2$ to $50$ subgroups, where one subgroup, or two in the designs with $10$ or $50$ subgroups, has effect $0.3$ and the others have no effect. The interim analysis is after $25$, $50$ or $100$ observations per subgroup, and the rule continues the best subgroup, the best two, or every subgroup whose interim $z$-statistic is at least one. We monitor the selected subgroups after every second observation, from two observations after the interim analysis onward, until their sequence excludes zero or $600$ observations are reached, with $\alpha = 0.05$ and $\rho = 0.1$, and we simulate each design $4{,}000$ times. In all designs and for all three procedures, the false coverage rate was at most $\numMaxFCR\%$, and at least $\numMinDeclared\%$ of the selected subgroups with the effect excluded zero before $600$ observations (Supplementary Material, Tables~S1 and~S20; Section~S11 shows the four sequences in one simulated trial, Fig.~S4).

We compare the mean numbers of observations at which a selected subgroup with the effect first excludes zero. Conditioning required fewer observations than splitting in every design, by about $\numSplitGainMin$ to $\numSplitGainMax$ observations, or $\numSplitRelMin\%$ to $\numSplitRelMax\%$, and the difference grows with the interim size, in line with the first-order term $2G/\delta^2$ of Theorem~\ref{thm:compare}(ii). Against widening there is no uniform order. All procedures are applied to the same simulated trials, and the paired differences have standard errors of $\numDiffSeMin$ to $\numDiffSeMax$ observations. Conditioning was faster by more than two standard errors in $\numCondFaster$ designs and slower in $\numCondSlower$ designs, and the difference was within two standard errors in the remaining $\numCondTied$ designs. More precisely, conditioning is faster with $50$ subgroups unless the interim analysis is late, whereas widening is faster under the threshold rule with $2$ to $10$ subgroups, for the best two of $10$, and with a late interim analysis. With two to four subgroups and a rank-based rule the two procedures are within $\numCloseMax$ observations of each other in these designs. The sign of the difference between widening and conditioning that the first-order terms of Theorem~\ref{thm:compare}(ii) predict agrees with the simulated one in all $\numDirectionOf$ designs in which both differences exceed two standard errors, although the theorem concerns tests against a fixed alternative and the simulated procedures use the mixture. In $\numSensRows$ variations of four of these designs, with other values of $\rho$, other effects, a maximum number of observations and another number of subgroups with the effect, conditioning needed $\numSensSplitMin$ to $\numSensSplitMax$ observations fewer than splitting, and it was faster than widening by more than two standard errors in $\numSensFaster$ rows and slower in $\numSensSlower$. The largest loss against widening, $\numSensWidenSlowest$ observations, occurred for the better of two subgroups when both had the effect (Supplementary Material, Table~S16).

\subsection{Stopping times, the lower bound and a design with one final analysis}
\label{sec:numerical-stopping}

We next consider the tests against a fixed alternative of Theorems~\ref{thm:compare} and~\ref{thm:lower} in the running example. At $\alpha = 0.05$, the lower bound for a conditionally valid test with power one is $\numBound$ observations after the interim analysis and $\numBoundEighty$ for a power of $80\%$, the selective test needs $\numSelStop$ observations and the split test $\numSplitMinusSel$ more, and the gap to the bound does not grow as $\alpha$ decreases, in agreement with Theorem~\ref{thm:lower} (Supplementary Material, Tables~S2 and~S3). The test with the smallest level of Corollary~\ref{cor:threshold} needs $\numThrStop$ observations. The widened test with $K/R = 2$ needs $\numWidenTwoStop$ observations, fewer than the bound, since it is not conditionally valid, and its level given the decision is $\numThrLevelWidenTwo\%$ (Supplementary Material, Table~S21). The selective confidence sequence, which does not use $\theta_1$, needs $\numMixStop$ observations when it is monitored after every observation, i.e.\ $\numMixRatio$ times the bound, and this ratio decreases to $\numMixRatioTwelve$ at $\alpha = 10^{-12}$. The difference to the bound exceeds the logarithmic term of Theorem~\ref{thm:mixture}(i) by $\numMixRemMin$ to $\numMixRemMax$ observations for levels from $0.05$ to $10^{-50}$ (Supplementary Material, Table~S13). In the long run the penalties of conditioning and splitting in the half-width vanish, whereas that of widening decreases only logarithmically, as Section~\ref{sec:longrun} predicts (Supplementary Material, Table~S4).

Validity at every time has a cost relative to a design with one final analysis. In the running example, a two-stage design with an inverse normal combination test \citep{lehmacher1999adaptive} at one-sided level $0.025$ declares a continuing subgroup with effect $0.3$ with probability $80\%$ after $\numFixTotalOneEighty$ observations in total and with probability $90\%$ after $\numFixTotalOneNinety$, whereas the selective sequence has excluded zero by then with probability $\numFixByOneEightyCond\%$ and $\numFixByOneNinetyCond\%$, reaches these probabilities only after $\numFixEightyPointOneCond$ and $\numFixNinetyPointOneCond$ observations and needs $\numFixMeanOneCond$ observations on average, against $\numFixMeanOneSplit$ for the split and $\numFixMeanOneUnadj$ for the unadjusted sequence. The unadjusted sequence, which can stop early, needs about as many observations on average as the design with power $90\%$, but it reaches the probabilities $80\%$ and $90\%$ only after $\numFixEightyPointOneUnadj$ and $\numFixNinetyPointOneUnadj$ observations. With two subgroups and closed testing the fixed design needs $\numFixTotalTwoEighty$ and $\numFixTotalTwoNinety$ observations. It controls the error probability over all trials, but not given the decision: a continuing subgroup without effect is declared with probability $\numFixNullGivenOneEighty\%$ and $\numFixNullGivenOneNinety\%$ with one subgroup, and $\numFixNullGivenTwoEighty\%$ and $\numFixNullGivenTwoNinety\%$ with two (Supplementary Material, Table~S18). A design with one final analysis that is valid given the decision separates the price of validity given the decision from that of validity at every time. The most powerful such test rejects when the $z$-statistic of all observations exceeds the critical value at which its level given continuation is $0.025$, and it needs $\numFixCondTotalOneEighty$ observations in total for $80\%$ power and $\numFixCondTotalOneNinety$ for $90\%$. Of the $\numFixPriceBothOneEighty$ observations between the combination test and the $80\%$ point of the selective sequence, $\numFixPriceDecisionOneEighty$ are thereby the price of validity given the decision and $\numFixPriceTimeOneEighty$ the price of validity at every time without knowledge of the effect.

\subsection{A design with binary responses}
\label{sec:binary}

The results of Sections~\ref{sec:theory} and~\ref{sec:expfam} do not need the normal model, and we illustrate them with binary responses, for which every number can be computed exactly by a recursion over the number of responders. A trial has $\numBinGroups$ subgroups with one arm each, the null value of the response probability is $\numBinNull$ and the alternative $\numBinAlt$, and a subgroup continues if at least $\numBinNeeded$ of its first $\numBinInterim$ patients respond, which is the first stage of a two-stage design of the kind proposed by \citet{simon1989optimal}. We fixed this design before computing its results. The selection probability is a binomial tail, $\numBinSelectNull\%$ under the null value and $\numBinSelectAlt\%$ under the alternative. Of the evidence $\numBinEvidence$ in the interim data, $\numBinDecision$ is in the decision, and given continuation $G = \numBinGain$ remains. Against the fixed alternative the selective test needs $\numBinTestCond$ further patients on average, the split test $\numBinTestSplit$ and the widened test $\numBinTestWiden$, whose level given the decision exceeds $5\%$ from $\numBinWidenFailsFrom$ continuing subgroups on, and the lower bound of Theorem~\ref{thm:lower} is $\numBinBound$. With the uniform mixing law on the response probability, which does not move with the hypothesized value, the selective set is an interval (Remark~\ref{rem:fixed}). For a continuing subgroup without effect it excluded the null value at some look up to $\numBinLong$ patients with probability $\numBinMissLongCond\%$, and the unadjusted sequence, which is that of \citet[formula~(3)]{robbins1970statistical}, did so with probability $\numBinMissLongUnadj\%$, so that this mild rule shows no failure of the simpler sequences either. The final test of the two-stage design has the level $\numBinDesignLevel\%$ over all trials and $\numBinDesignLevelGiven\%$ given continuation (Supplementary Material, Section~S11 and Table~S25).

%% file: main.bbl
\begin{thebibliography}{44}
\providecommand{\natexlab}[1]{#1}
\providecommand{\url}[1]{\texttt{#1}}
\expandafter\ifx\csname urlstyle\endcsname\relax
  \providecommand{\doi}[1]{doi: #1}\else
  \providecommand{\doi}{doi: \begingroup \urlstyle{rm}\Url}\fi

\bibitem[Amari(2016)]{amari2016information}
Shun-ichi Amari.
\newblock \emph{Information Geometry and Its Applications}.
\newblock Springer, Tokyo, 2016.
\newblock \doi{10.1007/978-4-431-55978-8}.

\bibitem[Benjamini and Yekutieli(2005)]{benjamini2005false}
Yoav Benjamini and Daniel Yekutieli.
\newblock False discovery rate--adjusted multiple confidence intervals for
  selected parameters.
\newblock \emph{J. Am. Statist. Assoc.}, 100\penalty0 (469):\penalty0 71--81,
  2005.
\newblock \doi{10.1198/016214504000001907}.

\bibitem[Brannath and Fischer(2026)]{brannath2026anytime}
Werner Brannath and Lasse Fischer.
\newblock Anytime-valid testing with e-values and confirmatory adaptive
  designs.
\newblock {\it arXiv}: 2606.00878v1, 2026.

\bibitem[Chen and Andrews(2023)]{chen2023optimal}
Jiafeng Chen and Isaiah Andrews.
\newblock Optimal conditional inference in adaptive experiments.
\newblock {\it arXiv}: 2309.12162v2, 2023.

\bibitem[Cortinovis et~al.(2026)Cortinovis, Kilian, and
  Caron]{cortinovis2026confidence}
Stefano Cortinovis, Valentin Kilian, and Fran{\c{c}}ois Caron.
\newblock Confidence sequences with informative, bounded-influence priors.
\newblock \emph{Electron. J. Statist.}, 20\penalty0 (2):\penalty0 4727--62,
  2026.
\newblock \doi{10.1214/26-EJS2575}.

\bibitem[de~la Pe{\~n}a et~al.(2026)de~la Pe{\~n}a, Lin, Alemayehu, and de~la
  Pe{\~n}a]{delapena2026mitigating}
Victor~K. de~la Pe{\~n}a, Fangyuan Lin, Demissie Alemayehu, and Victor~H. de~la
  Pe{\~n}a.
\newblock Mitigating the winner's curse while controlling multiplicity:
  e-process methods for anytime-valid inference in dose-ranging trials.
\newblock {\it arXiv}: 2607.07699v1, 2026.

\bibitem[de~Roos et~al.(2026)de~Roos, Chugg, Gr{\"u}nwald, and
  Ramdas]{deroos2026rao}
Dante de~Roos, Ben Chugg, Peter Gr{\"u}nwald, and Aaditya Ramdas.
\newblock Rao-{B}lackwellized e-variables.
\newblock \emph{Biometrika}, 2026.
\newblock \doi{10.1093/biomet/asag061}.
\newblock {\unskip, doi: 10.1093/biomet/asag061}.

\bibitem[Efron(1978)]{efron1978geometry}
Bradley Efron.
\newblock The geometry of exponential families.
\newblock \emph{Ann. Statist.}, 6\penalty0 (2):\penalty0 362--76, 1978.
\newblock \doi{10.1214/aos/1176344130}.

\bibitem[Fischer and Ramdas(2026)]{fischer2026improving}
Lasse Fischer and Aaditya Ramdas.
\newblock Improving {W}ald's (approximate) sequential probability ratio test by
  avoiding overshoot.
\newblock \emph{IEEE Trans. Inf. Theory}, 72\penalty0 (4):\penalty0 2457--2471,
  2026.
\newblock \doi{10.1109/TIT.2026.3658855}.

\bibitem[Fithian et~al.(2014)Fithian, Sun, and Taylor]{fithian2014optimal}
William Fithian, Dennis Sun, and Jonathan Taylor.
\newblock Optimal inference after model selection.
\newblock {\it arXiv}: 1410.2597v4, 2014.

\bibitem[{Food and Drug Administration}(2019)]{fda2019adaptive}
{Food and Drug Administration}.
\newblock \emph{Adaptive Designs for Clinical Trials of Drugs and Biologics:
  Guidance for Industry}.
\newblock U.S. Department of Health and Human Services, Silver Spring,
  Maryland, 2019.

\bibitem[Goeman and Solari(2024)]{goeman2024selection}
Jelle~J. Goeman and Aldo Solari.
\newblock On selection and conditioning in multiple testing and selective
  inference.
\newblock \emph{Biometrika}, 111\penalty0 (2):\penalty0 393--416, 2024.
\newblock \doi{10.1093/biomet/asad078}.

\bibitem[Gr{\"u}nwald et~al.(2024)Gr{\"u}nwald, de~Heide, and
  Koolen]{grunwald2024safe}
Peter Gr{\"u}nwald, Rianne de~Heide, and Wouter Koolen.
\newblock Safe testing.
\newblock \emph{J. R. Statist. Soc. {\rm B}}, 86\penalty0 (5):\penalty0
  1091--128, 2024.
\newblock \doi{10.1093/jrsssb/qkae011}.

\bibitem[Hao and Gr{\"u}nwald(2026)]{hao2026evalues}
Yunda Hao and Peter Gr{\"u}nwald.
\newblock E-values for exponential families: the general case.
\newblock \emph{Bernoulli}, 32\penalty0 (4):\penalty0 3113--42, 2026.
\newblock \doi{10.3150/26-BEJ1981}.

\bibitem[Hoff and Tokdar(2025)]{hoff2025selective}
Peter Hoff and Surya Tokdar.
\newblock Selective and marginal selective inference for exceptional groups.
\newblock {\it arXiv}: 2509.13538v1, 2025.

\bibitem[Howard et~al.(2021)Howard, Ramdas, McAuliffe, and
  Sekhon]{howard2021time}
Steven~R. Howard, Aaditya Ramdas, Jon McAuliffe, and Jasjeet Sekhon.
\newblock Time-uniform, nonparametric, nonasymptotic confidence sequences.
\newblock \emph{Ann. Statist.}, 49\penalty0 (2):\penalty0 1055--80, 2021.
\newblock \doi{10.1214/20-AOS1991}.

\bibitem[{International Council for Harmonisation}(2025)]{ich2025e20}
{International Council for Harmonisation}.
\newblock Adaptive designs for clinical trials {E20}.
\newblock ICH Harmonised Guideline, draft version endorsed on 25 June 2025,
  2025.

\bibitem[Kaufmann et~al.(2016)Kaufmann, Capp{\'e}, and
  Garivier]{kaufmann2016complexity}
Emilie Kaufmann, Olivier Capp{\'e}, and Aur{\'e}lien Garivier.
\newblock On the complexity of best-arm identification in multi-armed bandit
  models.
\newblock \emph{J. Mach. Learn. Res.}, 17\penalty0 (1):\penalty0 1--42, 2016.

\bibitem[Kivaranovic and Leeb(2021)]{kivaranovic2021length}
Danijel Kivaranovic and Hannes Leeb.
\newblock On the length of post-model-selection confidence intervals
  conditional on polyhedral constraints.
\newblock \emph{J. Am. Statist. Assoc.}, 116\penalty0 (534):\penalty0 845--57,
  2021.
\newblock \doi{10.1080/01621459.2020.1732989}.

\bibitem[Kivaranovic and Leeb(2024)]{kivaranovic2024tight}
Danijel Kivaranovic and Hannes Leeb.
\newblock A (tight) upper bound for the length of confidence intervals with
  conditional coverage.
\newblock \emph{Electron. J. Statist.}, 18\penalty0 (1):\penalty0 1677--701,
  2024.
\newblock \doi{10.1214/24-EJS2232}.

\bibitem[Lai(1976)]{lai1976confidence}
T.~L. Lai.
\newblock On confidence sequences.
\newblock \emph{Ann. Statist.}, 4\penalty0 (2):\penalty0 265--80, 1976.
\newblock \doi{10.1214/aos/1176343406}.

\bibitem[Lehmacher and Wassmer(1999)]{lehmacher1999adaptive}
Walter Lehmacher and Gernot Wassmer.
\newblock Adaptive sample size calculations in group sequential trials.
\newblock \emph{Biometrics}, 55\penalty0 (4):\penalty0 1286--90, 1999.
\newblock \doi{10.1111/j.0006-341X.1999.01286.x}.

\bibitem[Li et~al.(2026{\natexlab{a}})Li, Stallard, Glimm, and
  Kimani]{li2026unbiased}
Enyu Li, Nigel Stallard, Ekkehard Glimm, and Peter~K. Kimani.
\newblock Unbiased estimation in two-stage adaptive enrichment designs.
\newblock {\it arXiv}: 2605.06590v1, 2026{\natexlab{a}}.

\bibitem[Li et~al.(2026{\natexlab{b}})Li, Stallard, Glimm, Magirr, and
  Kimani]{li2026confidence}
Enyu Li, Nigel Stallard, Ekkehard Glimm, Dominic Magirr, and Peter~K. Kimani.
\newblock Confidence intervals for two-stage adaptive designs with
  subpopulation selection.
\newblock {\it arXiv}: 2603.13583v1, 2026{\natexlab{b}}.

\bibitem[Lorden(1970)]{lorden1970excess}
Gary Lorden.
\newblock On excess over the boundary.
\newblock \emph{Ann. Math. Statist.}, 41\penalty0 (2):\penalty0 520--7, 1970.
\newblock \doi{10.1214/aoms/1177697092}.

\bibitem[Lorden(1977)]{lorden1977nearly}
Gary Lorden.
\newblock Nearly-optimal sequential tests for finitely many parameter values.
\newblock \emph{Ann. Statist.}, 5\penalty0 (1):\penalty0 1--21, 1977.

\bibitem[Perry et~al.(2024)Perry, Xu, McGough, and Witten]{perry2024infer}
Ronan Perry, Zichun Xu, Olivia McGough, and Daniela Witten.
\newblock Infer-and-widen, or not?
\newblock {\it arXiv}: 2408.06323v3, 2024.

\bibitem[Pollak and Siegmund(1975)]{pollak1975approximations}
M.~Pollak and D.~Siegmund.
\newblock Approximations to the expected sample size of certain sequential
  tests.
\newblock \emph{Ann. Statist.}, 3\penalty0 (6):\penalty0 1267--1282, 1975.
\newblock \doi{10.1214/aos/1176343284}.

\bibitem[Pollak(1978)]{pollak1978optimality}
Moshe Pollak.
\newblock Optimality and almost optimality of mixture stopping rules.
\newblock \emph{Ann. Statist.}, 6\penalty0 (4):\penalty0 910--916, 1978.
\newblock \doi{10.1214/aos/1176344264}.

\bibitem[Pradilla et~al.(2024)Pradilla, Ratcliff, Hall, Saville, Allen, Paulon,
  McGlothlin, Lewis, Fitzgerald, Caveney, Li, Bain, Gomes, Jankowitz, Zenonos,
  Molyneaux, Davies, Siddiqui, Chicoine, Keyrouz, Grossberg, Shah, Singh,
  Bohnstedt, Frankel, Wright, and Barrow]{pradilla2024trial}
Gustavo Pradilla, Jonathan~J. Ratcliff, Alex~J. Hall, Benjamin~R. Saville,
  Jason~W. Allen, Giorgio Paulon, Anna McGlothlin, Roger~J. Lewis, Mark
  Fitzgerald, Angela~F. Caveney, Xiao~T. Li, Mark Bain, Joao Gomes, Brain
  Jankowitz, Georgios Zenonos, Bradley~J. Molyneaux, Jason Davies, Adnan
  Siddiqui, Michael~R. Chicoine, Salah~G. Keyrouz, Jonathan~A. Grossberg,
  Mitesh~V. Shah, Ranjeet Singh, Bradley~N. Bohnstedt, Michael Frankel,
  David~W. Wright, and Daniel~L. Barrow.
\newblock Trial of early minimally invasive removal of intracerebral
  hemorrhage.
\newblock \emph{New Engl. J. Med.}, 390\penalty0 (14):\penalty0 1277--89, 2024.
\newblock \doi{10.1056/NEJMoa2308440}.

\bibitem[Ramdas and Wang(2025)]{ramdas2025hypothesis}
Aaditya Ramdas and Ruodu Wang.
\newblock Hypothesis testing with e-values.
\newblock \emph{Found. Trends Statist.}, 1\penalty0 (1--2):\penalty0 1--390,
  2025.
\newblock \doi{10.1561/3600000002}.

\bibitem[Rasines and Young(2023)]{rasines2023splitting}
D.~Garc{\'\i}a Rasines and G.~A. Young.
\newblock Splitting strategies for post-selection inference.
\newblock \emph{Biometrika}, 110\penalty0 (3):\penalty0 597--614, 2023.
\newblock \doi{10.1093/biomet/asac070}.

\bibitem[Robbins(1970)]{robbins1970statistical}
Herbert Robbins.
\newblock Statistical methods related to the law of the iterated logarithm.
\newblock \emph{Ann. Math. Statist.}, 41\penalty0 (5):\penalty0 1397--409,
  1970.
\newblock \doi{10.1214/aoms/1177696786}.

\bibitem[Saha and Ramdas(2026)]{saha2026post}
Aytijhya Saha and Aaditya Ramdas.
\newblock Post-detection inference for sequential changepoint localization.
\newblock \emph{J. R. Statist. Soc. {\rm B}}, 88\penalty0 (5):\penalty0
  1722--43, 2026.
\newblock \doi{10.1093/jrsssb/qkag069}.

\bibitem[Saumard and Wellner(2014)]{saumard2014log}
Adrien Saumard and Jon~A. Wellner.
\newblock Log-concavity and strong log-concavity: a review.
\newblock \emph{Statist. Surv.}, 8:\penalty0 45--114, 2014.
\newblock \doi{10.1214/14-SS107}.

\bibitem[Simon(1989)]{simon1989optimal}
Richard Simon.
\newblock Optimal two-stage designs for phase {II} clinical trials.
\newblock \emph{Control. Clin. Trials}, 10\penalty0 (1):\penalty0 1--10, 1989.
\newblock \doi{10.1016/0197-2456(89)90015-9}.

\bibitem[Stallard and Kimani(2018)]{stallard2018uniformly}
Nigel Stallard and Peter~K. Kimani.
\newblock Uniformly minimum variance conditionally unbiased estimation in
  multi-arm multi-stage clinical trials.
\newblock \emph{Biometrika}, 105\penalty0 (2):\penalty0 495--501, 2018.
\newblock \doi{10.1093/biomet/asy004}.

\bibitem[Tarima and Flournoy(2024)]{tarima2024cost}
Sergey Tarima and Nancy Flournoy.
\newblock The cost of sequential adaptation and the lower bound for mean
  squared error.
\newblock \emph{Statist. Papers}, 65\penalty0 (9):\penalty0 5529--53, 2024.
\newblock \doi{10.1007/s00362-024-01565-x}.

\bibitem[Toyoda and Uematsu(2025)]{toyoda2025sequential}
Masaki Toyoda and Yoshimasa Uematsu.
\newblock Sequential correct screening and post-screening inference.
\newblock {\it arXiv}: 2508.14596v1, 2025.

\bibitem[Wang and Ramdas(2025)]{wang2025ttests}
Hongjian Wang and Aaditya Ramdas.
\newblock Anytime-valid $t$-tests and confidence sequences for {G}aussian means
  with unknown variance.
\newblock \emph{Sequent. Anal.}, 44\penalty0 (1):\penalty0 56--110, 2025.
\newblock \doi{10.1080/07474946.2024.2428245}.

\bibitem[Wang et~al.(2025)Wang, Dandapanthula, and Ramdas]{wang2025anytime}
Hongjian Wang, Sanjit Dandapanthula, and Aaditya Ramdas.
\newblock Anytime-valid {FDR} control with the stopped e-{BH} procedure.
\newblock \emph{Statist. Prob. Lett.}, 226:\penalty0 110512, 2025.
\newblock \doi{10.1016/j.spl.2025.110512}.

\bibitem[Xu et~al.(2024)Xu, Wang, and Ramdas]{xu2024post}
Ziyu Xu, Ruodu Wang, and Aaditya Ramdas.
\newblock Post-selection inference for e-value based confidence intervals.
\newblock \emph{Electron. J. Statist.}, 18\penalty0 (1):\penalty0 2292--338,
  2024.
\newblock \doi{10.1214/24-EJS2253}.

\bibitem[Yekutieli(2012)]{yekutieli2012adjusted}
Daniel Yekutieli.
\newblock Adjusted {B}ayesian inference for selected parameters.
\newblock \emph{J. R. Statist. Soc. {\rm B}}, 74\penalty0 (3):\penalty0
  515--41, 2012.
\newblock \doi{10.1111/j.1467-9868.2011.01016.x}.

\bibitem[Zhu et~al.(2026)Zhu, Titman, and Wan]{zhu2026confidence}
Jinyu Zhu, Andrew Titman, and Fang Wan.
\newblock Confidence intervals and point estimates for treatment effects in
  adaptive enrichment designs.
\newblock \emph{Statist. Meth. Med. Res.}, 35\penalty0 (4):\penalty0 827--46,
  2026.
\newblock \doi{10.1177/09622802261423180}.

\end{thebibliography}
